\documentclass[%
 preprint,
superscriptaddress,
 amsmath,amssymb,
 aps, physrev,
]{revtex4-2}

\usepackage{xcolor}
\usepackage{graphicx}
\usepackage{dcolumn}
\usepackage{bm}
\usepackage{float} 

\begin{document}

\preprint{APS/123-QED}

\title{\textbf{A model study of type-XY spin-orbit torque switching under out-of-plane magnetic anisotropy} 
}%

\author{Qingyuan Shu}
\email{Contact author: qyshu@g.ucla.edu}
\affiliation{
Department of Electrical and Computer Engineering, University of California Los Angeles, Los Angeles, California, USA
}

\author{Junzheng Guan}
\affiliation{
Department of Electrical and Computer Engineering, University of California Los Angeles, Los Angeles, California, USA
}%

\author{Puyang Huang}
\affiliation{
Department of Electrical Engineering, Stanford University, Stanford, California, USA
}%

\author{Yang Cheng}
\affiliation{
Department of Electrical and Computer Engineering, University of Massachusetts, Lowell, Massachusetts, USA
}%

\author{Shan X. Wang}
\affiliation{
Department of Electrical Engineering, Stanford University, Stanford, California, USA
}
\affiliation{
Department of Material Science and Engineering,  Stanford University, Stanford, CA, USA
}

\author{Kang L. Wang}
\email{Contact author: wang@ee.ucla.edu}
\affiliation{
Department of Electrical and Computer Engineering, University of California Los Angeles, Los Angeles, California, USA
}
\affiliation{
Department of Material Science and Engineering, University of California Los Angeles, Los Angeles, California, USA
}


\date{\today}

\begin{abstract}
Type-XY spin-orbit torque (SOT) switching has emerged as a promising route to combine field-free operation with reduced switching current and device area in in-plane magnetic tunnel junctions. However, the stability and transient dynamics governing this intermediate torque geometry remain elusive. In this work, we analyze type-XY SOT switching from a dynamical system perspective using macrospin simulations and derive analytical expressions for both the critical current density $J_{c0}$ and the characteristic switching time $t_{SW}$ from the linearized Landau-Lifshitz-Gilbert equation. By decomposing the spin polarization into components parallel and transverse to the magnetic easy axis, we show that the parallel component primarily governs the local stability threshold and hence $J_{c0}$, whereas the transverse component reduces the precession timescale $\tau_0$, leading to an intrinsic trade-off for choosing the easy-axis canted angle $\phi_0$. We then identify the out-of-plane (OOP) anisotropy constant $K_u$ as a control parameter that can overcome this trade-off while preserving device thermal stability. Increasing $K_u$ simultaneously reduces the intrinsic critical current density and accelerates switching by reducing the precession time. When field-like torque is included, $K_u$ also influences the nonlinear dynamics, suppressing random switching under negative field-like torque-to-damping-like torque ratio and promoting more deterministic switching. These results provide a unified picture of type-XY SOT dynamics and highlight OOP anisotropy as an effective degree of freedom for type-XY SOT switching optimization.
\end{abstract}

\maketitle



\section{\label{sec:level1}Introduction}

The spin-orbit torque (SOT) arising from charge-to-spin conversion mechanisms, including the spin Hall effect (SHE)\cite{SHE_1,SHE_2,SHE_Ta}, Rashba-Edelstein effect (REE)\cite{REE_1,REE_2}, and recently explored orbital Hall effect (OHE)\cite{OHE_1,OHE_2}, enables efficient electrical manipulation of magnetization. It is recognized as a next-generation switching mechanism for magnetic random access memory (MRAM) technologies, owing to its fast write speed, high device endurance, low read disturbance, and potential for low power consumption. In the past, SOT switching of perpendicular magnetic tunnel junction (pMTJ) has been widely explored due to the promising high device density \cite{pMTJ_1,pMTJ_2,pMTJ_3,pMTJ_4}. In pMTJs, the uniaxial perpendicular anisotropy originates primarily from orbital hybridization at the CoFe alloy and MgO interface \cite{iPMA_origin_1,iPMA_origin_2}, while ferromagnet/heavy metal (FM/HM) interface and magnetocrystalline anisotropy could also be the source \cite{iPMA_CoPd,iPMA_CoPt, pMCA_Bruno,pMCA_1,pMCA_2,pMCA_3}. However, for pMTJ to be switched by SOT, mirror symmetry of system must be broken \cite{pMTJ_SOT_review,pMTJ_mirror}. This could be achieved by means such as built-in IP field \cite{MHM_1,MHM_2}, structural asymmetry \cite{pMTJ_mirror,fieldfree_chiral} and unconventional out-of-plane (OOP) torque \cite{OOP_torque_CoFeB,OOP_torque_MnPd3,OOP_torque_WTe2_PtTe2,OOP_torque_crystal}, which could introduce additional device integration challenges.

Recently, in-plane (IP) MTJ has reemerged because different relative orientations between the magnetic easy axis and spin polarization can offer distinct advantages  \cite{InPlane_benefit,TypeY_1,TypeY_2}. In a type-Y configuration, the easy axis of the IP MTJ is parallel to the spin polarization accumulated at the FM/HM interface. The SOT switching is magnetic field-free, promoting simpler device integration \cite{TypeY_3}. In a type-X configuration, the IP easy axis is orthogonal to the spin polarization, and the device offers lower switching current and reduced bitcell area than the type-Y configuration \cite{TypeX_1,CFP,MRAM_area,NE_64kb}. As the type-X configuration also requires external magnetic field, an intermediate type-XY configuration, where the easy axis is canted between the parallel and orthogonal directions is introduced \cite{TypeXY_canted}. Recent experimental study has demonstrated both improved write efficiency and a complementary data recording capability unique to the type-XY configuration\cite{TypeXY_TSMC,TypeXY_Tohoku}. 

Despite the growing interest, an analytical understanding of the magnetization stability and transient dynamics governing type-XY SOT switching remains elusive. In particular, the effect of the OOP anisotropy on the type-XY SOT switching, in terms of both its angular dependence and switching speed, is underexplored.

In this work, we analyze type-XY SOT switching from a dynamical-systems perspective, focusing on how damping-like torque (DLT) configuration and OOP anisotropy modify the stability and switching of the magnetization. First, we utilize macrospin simulation to demonstrate the dependence of type-XY switching on the first order OOP anisotropy constant $K_u$. During the beginning phase of switching, the magnetization undergoes precession with growing amplitude before switching. We denote the first crossing of this growing process with zero as the characteristic switching time $t_{SW}$, as it dominates the majority of the switching period. Next, an analytical derivation of linearized Landau-Lifshitz-Gilbert (LLG) equation is provided at arbitrary canted angle $\phi_0$ by decomposing the SOT into parallel and transverse components. The first-order approximation to critical switching condition and $t_{SW}$ are obtained, which are used to analyze the parameter dependence of type-XY dynamics on $\phi_0$ and $K_u$. Finally, we include field-like torque (FLT) and show that $K_u$ not only modifies the local stability of the magnetization, but also changes the nonlinear dynamical states during switching, suppressing random switching under a negative FLT-to-DLT ratio and promoting deterministic switching.

\section{\label{sec:level1}Model Definition}
\begin{figure*}[h]
\includegraphics[scale = 0.7]{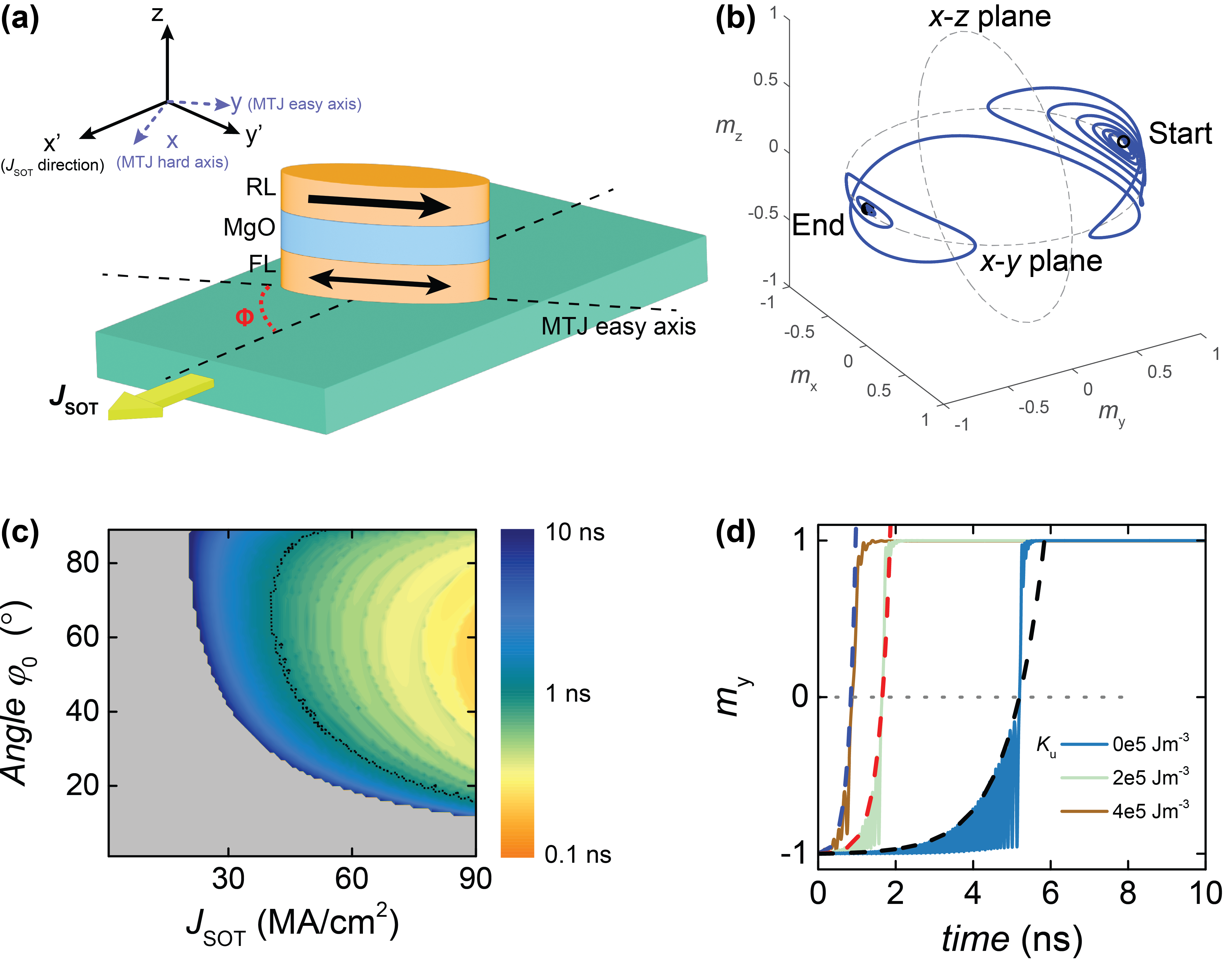}
\caption{\label{fig: 1} (a) Schematic illustration of type-XY SOT MTJ. (b) A typical trajectory of typical type-XY switching at $K_u = 0$ Jm\textsuperscript{-3}, $\phi_0 = 45^\circ$, and $J_{SOT} = 50$ MA/cm\textsuperscript{2}. (c) Switching trajectories of $m_y$ component under different anisotropy coefficients. (d) Dynamical switching diagram for different type-XY configuration.}
\end{figure*}

A typical type-XY device archite is illustrated in Fig. \ref{fig: 1}(a), where a spin current carrying spin polarization $\bm{\sigma}$ parallel to the $y'$-direction is injected into the magnetic layer, exerting SOT on the magnetization. The MTJ of an elliptical nanodot shape is canted away from the current direction by angle $\phi_0$. The dynamics of the magnetization are governed by the LLG equation with DLT,
\begin{eqnarray}
    \dot{\bm{m}} = -\gamma_0\bm{m}\times\bm{H}_{eff} + \alpha\bm{m}\times\dot{\bm{m}} + \gamma_0H_{SH}\bm{m}\times(\bm{m}\times\bm{\sigma}).
    \label{eqn: LLG}
\end{eqnarray}
The DLT strength $H_{SH}$ is expressed in terms of current density $J_{SOT}$, the spin Hall angle $\theta_{SH}$, the saturation magnetization $M_s$ and the thickness of the ferromagnetic layer $t_{FM}$ such that $H_{SH} = \frac{\hbar\theta_{SH}J_{SOT}}{2e\mu_0M_st_{FM}}$. $\bm{H}_{eff}$ is the effective field governed by the magnetic free energy density $w$,
\begin{equation}
    \bm{H}_{eff} = -\frac{1}{\mu_0M_s}\frac{\delta w}{\delta\bm{m}}.
\end{equation}
In the macrospin limit,
\begin{equation}
    w = \frac{1}{2}\mu_0M_s^2(N_xm_x^2 + N_ym_y^2 + N_zm_z^2) + K_u(1-m_z^2),
    \label{eqn: Energy}
\end{equation}
where $N_i$, $i=x,y,z$, are the demagnetization factors characterizing the shape anisotropy of the ferromagnet, and $K_u$ is the first-order OOP uniaxial anisotropy. To facilitate the analysis, the magnetization direction $\bm{m} = \sin\theta\cos\phi\bm{e}_x + \sin\theta\sin\phi\bm{e}_y + \cos\theta\bm{e}_z$ is written in spherical coordinates, and the dynamics (without spin-torque) in the $\theta$-$\phi$ coordinates is transformed from (\ref{eqn: LLG}),
\begin{equation}
    \left\{
    \begin{array}{ccc}
        \dot{\theta} &= &-\displaystyle\frac{\gamma_0}{(1+\alpha^2)\mu_0 M_s}\left(\alpha\frac{\partial w}{\partial\theta} + \frac{1}{\sin{\theta}}\frac{\partial w}{\partial\phi}\right) + \dot{\theta}_{SOT},\\
        \dot{\phi} &= &\displaystyle\frac{\gamma_0}{(1+\alpha^2)\mu_0M_s}\left(\frac{1}{\sin{\theta}}\frac{\partial w}{\partial\theta} - \frac{\alpha}{\sin^2{\theta}}\frac{\partial w}{\partial\phi}\right) + \dot{\phi}_{SOT}.
    \end{array}
    \right.
    \label{eqn: LLG_sphere}
\end{equation}
The DLT of the form $\gamma_0H_{SH}\bm{m}\times(\bm{m}\times\bm{\sigma})$ is also transformed into spherical coordinates, resulting in
\begin{equation}
    \dot{\theta}_{SOT} = \frac{\gamma_0H_{SH}}{1+\alpha^2}\left[\cos\phi_0(\cos\theta\cos\phi + \alpha\sin\phi) - \sin\phi_0(\cos\theta\sin\phi-\alpha\cos\phi)\right],
    \label{eqn: SOT_theta}
\end{equation}
and  
\begin{equation}
    \dot{\phi}_{SOT} = \frac{\gamma_0H_{SH}}{1+\alpha^2}\left[\cos\phi_0\left(\alpha\cot\theta\cos\phi -\frac{\sin\phi}{\sin\theta}\right) + \sin\phi_0\left(-\alpha\cot\theta\sin\phi -\frac{\cos\phi}{\sin\theta}\right)\right].
    \label{eqn: SOT_phi}
\end{equation}
Equations (\ref{eqn: SOT_theta}) and (\ref{eqn: SOT_phi}) contain terms proportional to both $\cos\phi_0$ and $\sin{\phi_0}$, corresponding to spin polarization transverse and parallel to the easy axis. The complete macrospin type-XY SOT dynamics is therefore described by combining Equations (\ref{eqn: Energy})-(\ref{eqn: SOT_phi}).
\begin{table*}
\caption{\label{tab: Parameters}Parameters used for macrospin simulation and analysis}
\begin{ruledtabular}
\begin{tabular}{ccc}
  Symbol & Quantity & Value\\ \hline
  $M_s$ & Saturation magnetization& $10^6$ A/m \\
 $\alpha$& Gilbert damping constant
 & 0.03\\
$\theta_{SH}$ & Spin Hall angle & 0.6\\
$W\times L\times t_{FM}$ & Elliptical FM nanopillar shape & $30\times90\times2$ nm\textsuperscript{3}\\
$N_x,N_y,N_z$ & Demagnetization factors & $0.0963,0.0241,0.8796$\\
$K_u$ & OOP uniaxial magnetic anisotropy\footnote{$K_u$ value is chosen to maintain thermal stability} & $<4.9\times10^5$ Jm\textsuperscript{-3}\\
$t_{SOT}$ & SOT bus thickness & $7$ nm\\
$\rho_{SOT}$ & SOT bus resistivity & $200\,\mathrm{\mu\Omega}$cm\\
$R_{path}$ & Write path parasitic resistance & $2\,\mathrm{k\Omega}$
\end{tabular}
\end{ruledtabular}
\end{table*}

To model the dynamics more realistically, parameters in Table \ref{tab: Parameters} are adopted throughout the study unless explicitly stated otherwise. The experimental values of the spin Hall angle $\theta_{SH}$ in heavy metal SOT bus typically range from 0.1 to 0.6 \cite{SHE_Ta, SHE_Pt_Au,SHE_W_1,SHE_W_2,SHE_WTa_1,NE_64kb}. An absolute value of 0.6 is chosen for $\theta_{SH}$ based on a recent work in the growth of $\beta$-phase tungsten \cite{NE_64kb}. The elliptical FM nanopillar is assumed to have a size of $30\times90\times2,nm^3$ ($W\times L\times t_{FM}$). From micromagnetic simulation \cite{MuMax3}, the demagnetization factors $N_x\sim 0.0963$, $N_y\sim0.0241$, and $N_z\sim0.8796$ are extracted. The relation $N_z\gg N_x>N_y$ is consistent with the shape of the nanopillar, as the major axis along the $y$-direction is the longest while the OOP $z$-direction is the shortest dimension. Consequently, under shape anisotropy alone, the thermal stability is governed by the in-plane anisotropy energy density between the easy $y$-axis and hard $x$-axis, which scales with $N_x$-$N_y$, 
\begin{equation}
    w_{bxy} \approx \frac{1}{2}\mu_0M_s^2(N_x - N_y).
\end{equation}
A thermal stability of 45.6 at room temperature is calculated based on parameters in Table \ref{tab: Parameters}. In Fig. \ref{fig: 1}(b), a typical type-XY switching trajectory at $K_u = 0$ Jm\textsuperscript{-3} and $\phi_0 = 45^\circ$ is illustrated. The magnetization starts with precessional motion near equilibrium before passing the $x$-$z$ plane at which the characteristic switching time $t_{SW}$ is defined. Because of the transverse component of the spin polarization in type-XY dynamics, the precessional trajectory is slightly biased towards the +$x$ direction.

When changing canted angle $\phi_0$ and SOT current density $J_{SOT}$, $t_{SW}$ changes continuously. A dynamic map of $t_{SW}$ at $K_u = 0$ is obtained by numerically integrating the LLG equation using the 4th order Runge-Kutta method and plotted in Fig. \ref{fig: 1}(c). The gray area in Fig. \ref{fig: 1}(c) represents the subcritical regime where the spin torque is not strong enough to overcome anisotropy. As current density increases, the magnetization first becomes switchable near $\phi_0 = 90^\circ$, corresponding to the type-Y geometry. Considerably larger current density is required to switch the magnetization at smaller canting angles, consistent with a previous report. While easier to switch at $90^\circ$, the switching speed is not the fastest under type-Y configuration \cite{KMC}. As indicated by the dotted line, which corresponds to $t_{SW} = 1$ ns, the switching time is larger both near $90^\circ$ and at small canting angles, suggesting that an intermediate type-XY configuration, where both X and Y components of SOT present, offers fastest switching speed.

Besides from canted angle $\phi_0$, the OOP anisotropy constant $K_u$ has been explored and it was shown that OOP anisotropy field and switching current density increase with a more negative anisotropy constant \cite{CFP}. Due to the thin-film-like geometry of the MTJ nanopillar, the demagnetization factor $N_z\gg N_x$, implying a much greater OOP energy barrier than the in-plane barrier. Their energy difference would allow for a range of positive OOP uniaxial anisotropy ($K_u < 4.9\times10^5$) Jm\textsuperscript{-3} while maintaining both the in-plane easy axis and the thermal stability. As $K_u$ increases from $0$ Jm\textsuperscript{-3} to $4\times10^5$ Jm\textsuperscript{-3}, the time it takes for magnetization to escape from its original energy minimum significantly reduced, as shown in Fig. \ref{fig: 1}(d). To quantify the comparison, an exponential fit was used to highlight the attempt magnetization moving away from $m_y = -1$ and the exponential growth crosses $m_y = 0$ at 5.2, 1.6, and 0.9 ns respectively, corresponding to the $t_{SW}$. These results suggest that OOP anisotropy plays a critical role of deciding type-XY switching speed. In the following sections, we investigate analytically the type-XY switching dynamics by decomposing the SOT and how the OOP anisotropy $K_u$ controls the characteristic time.

\section{\label{sec:level1}Analytical formula of type-XY switching dynamics}
In this section, the analytical formula from the linearized LLG equations in the $\theta$-$\phi$ coordinates are derived to reveal both the critical current density $J_{c0}$ and the switching time $t_{SW}$.

\subsection{\label{sec:level2}Intrinsic type-XY switching condition}
\begin{figure*}[h]
\includegraphics[scale=0.7]{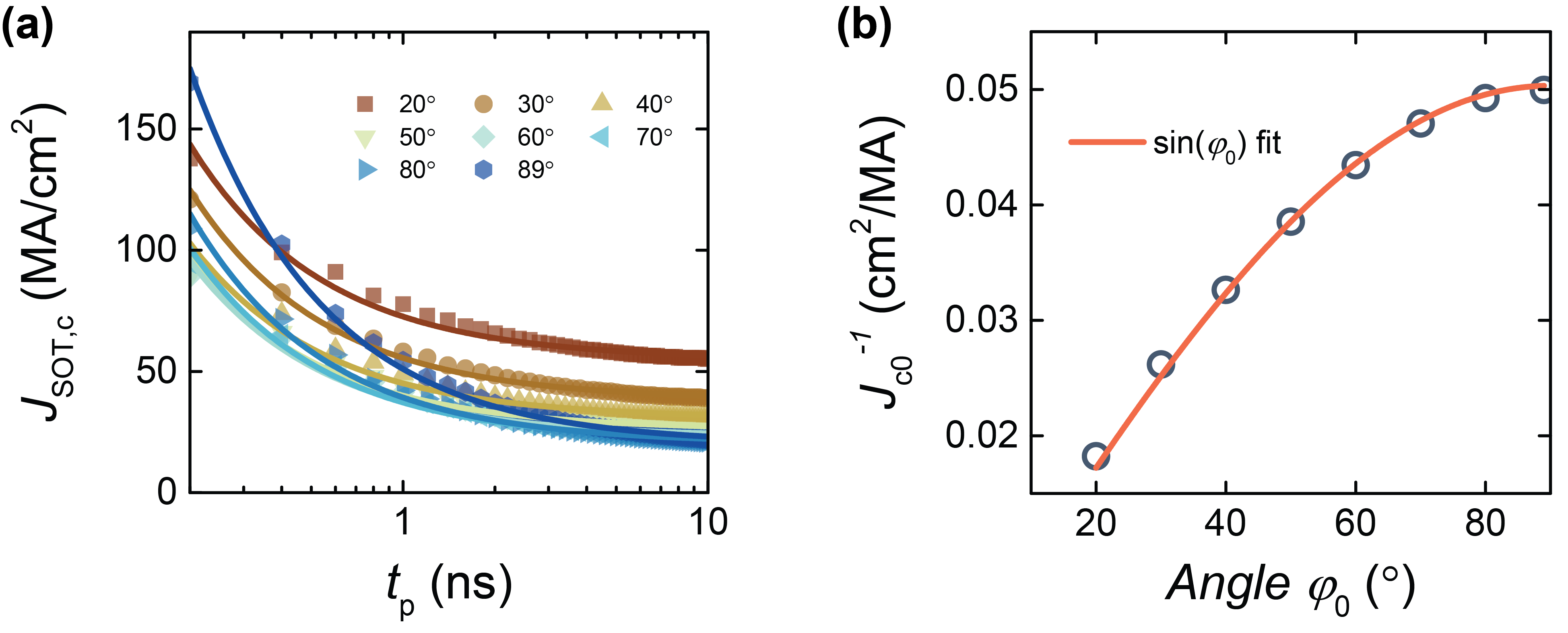}
\caption{\label{fig: 2} (a) Current density and pulse width $t_p$ dependence of type-XY switching, with $\phi_0= 90^\circ$ meaning type-Y switching. Straight lines are fitting by Eqn. (\ref{eqn: Jc fit}). (b) Inverse of $J_{c0}$ from fitting vs. canted angle $\phi_0$.}
\end{figure*}

For nanosecond precessional switching, the critical current density $J_{SOT,c}$ follows an inverse pulse width relation,
\begin{equation}
J_{SOT,c} \approx J_{c0}\left(1 + \frac{\tau_0}{t_p}\right),
\label{eqn: Jc fit}
\end{equation}
where $\tau_{0}$ is a characteristic precessional time and $t_p$ is the pulse width \cite{AKent,CFP}. The numerically extracted switching current density versus pulse width is then fitted using Eqn. (\ref{eqn: Jc fit}) shown in Fig. \ref{fig: 2}(a). At long pulse widths, the switching current density is the lowest at larger canting angles near $90^\circ$ and shifts towards smaller angles ($\sim60^\circ$) as the pulse width decreases to the sub-nanosecond regime. Further reducing canted angle, the critical current density rises again. This shifting highlights an intermediate angle possessing both parallel and transverse SOT is optimal for type-XY switching. To understand the angular dependence, the intrinsic critical current density is investigated analytically first.

To evaluate the critical switching condition, it is necessary to determine if the torque-balanced position attracts or repels magnetization \cite{Taniguchi,arXiv_2T}. In the absence of the SOT, the magnetization remains along the easy-axis direction $\bm{e}_y$, corresponding to the torque-balanced position $(\theta^\ast,\phi^\ast) = (\pi/2,\pi/2)$ and $(\pi/2,3\pi/2)$. When a spin current is injected into the FM layer, the resulting DLT perturbs the magnetization away from the equilibrium such that $\theta\simeq\theta^\ast + \delta\theta$ and $\phi\simeq\phi^\ast + \delta\phi$, where $\delta\theta$ and $\delta\phi$ are the perturbations in the polar and azimuthal angles. Decomposing the spin polarization into transverse and parallel components, the parallel type-Y component exerts no torque at the equilibrium and therefore does not directly shift its position, although it modifies the local stability, similar to STT switching of magnetization \cite{JZS,non_linear_magnetization_dynamics}. In contrast, the transverse type-X component produces a finite torque at the equilibrium and directly displaces the magnetization away from the easy axis, similar to SOT switching of a pMTJ \cite{Taniguchi}. Linearizing the LLG equation about the original torque-balanced position while separating the contributions from the parallel torque component ($\sin{\phi_0}$) and the transverse torque component ($\cos{\phi_0}$), the following linear equations are obtained
\begin{eqnarray}
\frac{d}{dt}\left[\begin{array}{c}
         \delta\theta \\
         \delta\phi
    \end{array}\right] &=& \frac{\gamma_0}{1+\alpha^2}\left[\begin{array}{cc}
        \alpha H_{k\perp}  + H_{SH}\sin\phi_{0} & H_{xy} - \alpha H_{SH}\sin\phi_0  \\
        -H_{k\perp} + \alpha H_{SH}\sin\phi_0 & \alpha H_{xy} + H_{SH}\sin\phi_0
    \end{array}\right]\left[\begin{array}{c}
         \delta\theta  \\
         \delta\phi 
    \end{array}\right]\nonumber\\
 & & + \frac{\gamma_0}{1+\alpha^2}H_{SH}\cos\phi_0\left[\begin{array}{c}
         \alpha  \\
         -1 
    \end{array}\right],
    \label{eqn: Linearized_LLG}
\end{eqnarray}
where the IP and OOP anisotropy field are denoted as $H_{xy} = M_s(N_y-N_x)$ and $H_{k\perp} = \frac{2K_u}{\mu_0M_s} - M_s(N_z - N_y)$ respectively. For a $K_u = 0$ Jm\textsuperscript{-3}, the anisotropy field takes -$908$ Oe and -$10750$ Oe in the IP and OOP direction respectively due to the thin-film geometry. 

Strictly speaking, the above analysis should to be done at the actual equilibrium under the complete type-XY SOT, but it could run into a major challenge that the new equilibrium is either unpleasant to solve or even not analytical. Therefore, in our following analysis, we keep the linearization only at the initial torque balanced position. For wide range of angle $\phi_0$ and $K_u$, our assumption provide fairly accurate estimation of critical current density (Appendix A). Under this approximation, the switching threshold can be expressed as
\begin{equation}
    H_T = \alpha(H_{xy} + H_{k\perp}) + 2H_{SH}\sin{\phi_{0}}.
    \label{eqn: threshold}
\end{equation}

At the critical switching condition condition $H_T = 0$, the parallel component of the spin polarization generates sufficiently strong DLT to overcome the intrinsic damping under the energy landscape defined by $H_{xy}$ and $H_{k\perp}$. The intrinsic type-XY critical switching current density is therefore
\begin{equation}
    J_{c0} = \frac{e\alpha\mu_0M_st_{FM}}{\hbar\theta_{SH}\sin{\phi_0}}|H_{xy} + H_{k\perp}|.
    \label{eqn: Jc0}
\end{equation}
As shown in Fig. \ref{fig: 2}(b), the inverse of the fitted $J_{c0}$ vs. $\phi_0$ matches well with a sine function, suggesting the angular dependence derived in Eqn. (\ref{eqn: Jc0}) is suitable. Therefore, when comparing more type-X (closer to $\phi_0 = 0^\circ$) and more type-Y (closer to $\phi_0 = 90^\circ$) configuration, the latter is more efficient at destabilizing the magnetization, explaining the observed switching onset in Fig. \ref{fig: 1}(c).

\subsection{\label{sec:level2}Type-XY switching speed}
To examine how the combination of parallel and transverse spin polarization components influences the dynamics, Eqn. (\ref{eqn: Linearized_LLG}) is solved analytically from which $t_{SW}$ is analyzed. For type-XY configuration, the general solution to the linearized dynamics take the following form,
\begin{equation}
    \left\{\begin{array}{ccc}
        \delta\theta &= & A\displaystyle\left(e^{rt/2}\cos{\frac{\omega t}{2}} - 1\right) - B e^{rt/2}\sin\frac{\omega t}{2}\\
        \delta\phi &= & C\displaystyle\left(e^{rt/2}\cos{\frac{\omega t}{2}} - 1\right) - D e^{rt/2}\sin\frac{\omega t}{2},
    \end{array}\right.
    \label{eqn: solution}
\end{equation}
where the coefficient $r$ characterizes a local exponential growth (decay) of magnetization along the easy-axis under SOT current density higher (lower) than the critical value; the coefficient $\omega$ is the local oscillation frequency. While Eqn. (\ref{eqn: solution}) traces the actual magnetization dynamics only in the vicinity of the torque-balanced point, it can provide useful insight because the exponential growth of the precessional switching makes up a major portion of the switching time as shown earlier in Fig. \ref{fig: 1}(d). In addition, Eqn. (\ref{eqn: solution}) follows the same parameter-dependence of the actual LLG non-linear dynamics, making it suitable for $t_{SW}$ analysis. In general, we expect Eqn. (\ref{eqn: solution}) to be relevant to an incubation time of the magnetization switching under different parameter $\phi_0$, $K_u$, $\alpha$ and etc., provided that the single domain limit is hold. 

\begin{figure}[h]
\includegraphics[scale=0.7]{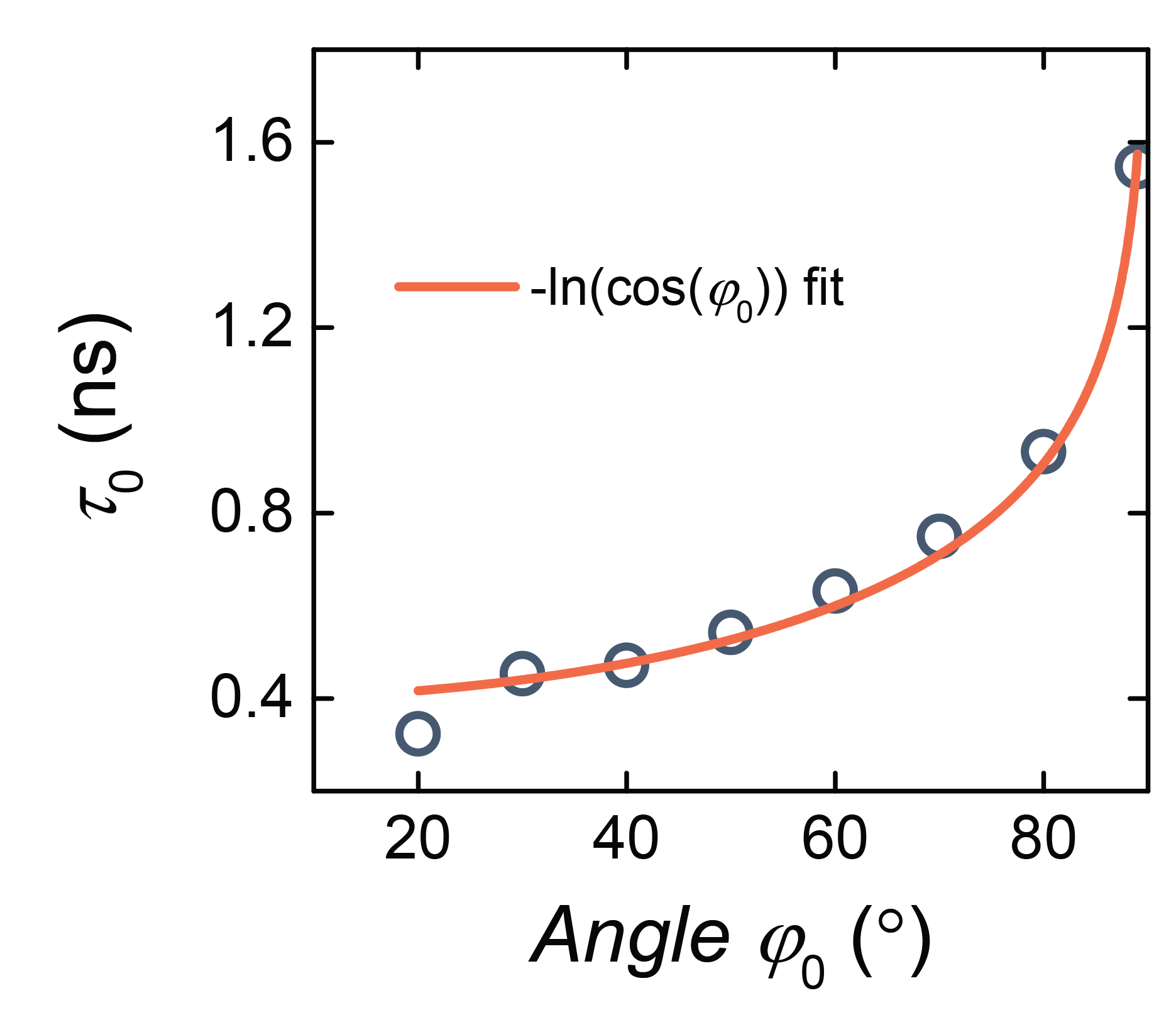}
\caption{\label{fig: 3} (a) Angular dependence of the precessional time $\tau_0$ under type-XY dynamics. Straight lines are fitting by Eqn. (\ref{eqn: tau0}).}
\end{figure}

As previously defined, $t_{SW}$ is found at the first-crossing of $m_y \simeq 1 - \frac{\delta\theta^2 + \delta\phi^2}{2}$ to the $x$-$z$ plane. With further simplification shown in Appendix C,
\begin{equation}
    t_{SW} \approx \frac{2}{\gamma_0H_T}\ln\left(\frac{\sqrt{2H_{xy}H_{k\perp}}}{H_{SH}\cos\phi_0}\right)
    \label{eqn: tSW}
\end{equation}
Eqn. (\ref{eqn: tSW}) shows that the switching time is inversely proportional to the excess parallel spin torque above the critical threshold. Further assuming $t_{SW}$ is equal to $t_p$ in Eqn. (\ref{eqn: Jc fit}), an approximate expression for $\tau_0$ can be written as
\begin{equation}
    \tau_0 \approx \frac{1}{\alpha\gamma_0|H_{k\perp}+H_{xy}|}\ln\left(\frac{\sqrt{2H_{k\perp}H_{xy}}}{H_{SH}\cos\phi_0}\right).
    \label{eqn: tau0}
\end{equation}
Because Eqn. (\ref{eqn: tau0}) intrinsically depends on the effective field strength of SOT, it suggests that the inverse $t_p$ relation in Eqn. (\ref{eqn: Jc fit}) is not strictly hold for type-XY configuration. However, it may serve as an approximated expression to investigate the angular dependence of the type-XY switching speed. The $\cos\phi_0$ angular dependence suggests lower $\tau_0$ is achieved when moving towards type-X configuration, in contrary to stronger destabilization at type-Y configuration. To confirm the angular dependence, the $\tau_0$ parameters extracted from previous fitting is plotted in in Fig. \ref{fig: 3}. A general agreement with the $\ln(\cos^{-1}\phi_0)$ trend is observed, which underlines the reason why the optimal switching condition lies at an intermediate angle where parallel and transverse components of the spin polarization co-exist \cite{KMC}. In addition, from Fig. \ref{fig: 3}, the transverse spin polarization is more effective at speeding up the magnetization dynamics at larger canting angles. Combining with stronger destabilization by transverse SOT component, it explains why the fast switching can be achieved at relatively large $\phi_0$ as shown previously in Fig. \ref{fig: 2}(a).

\subsection{\label{sec:level2}Out-of-plane anisotropy dependence}
From Eqn. (\ref{eqn: Jc0}) of $J_{c0}$ and Eqn. (\ref{eqn: tau0}) of $\tau_0$, it is observed that the OOP anisotropy field $H_{k\perp}$ is involved in both. Changing anisotropy constant $K_u$ modifies the intrinsic nonlinear dynamics and therefore changes both the switching threshold and the characteristic switching time. Different from $\phi_0$, which faces a trade-off between easier destabilization and faster dynamics, $K_u$ adjustment can reduce $J_{c0}$ and $\tau_0$ simultaneously. 

\begin{figure}[h]
\includegraphics[scale=0.85]{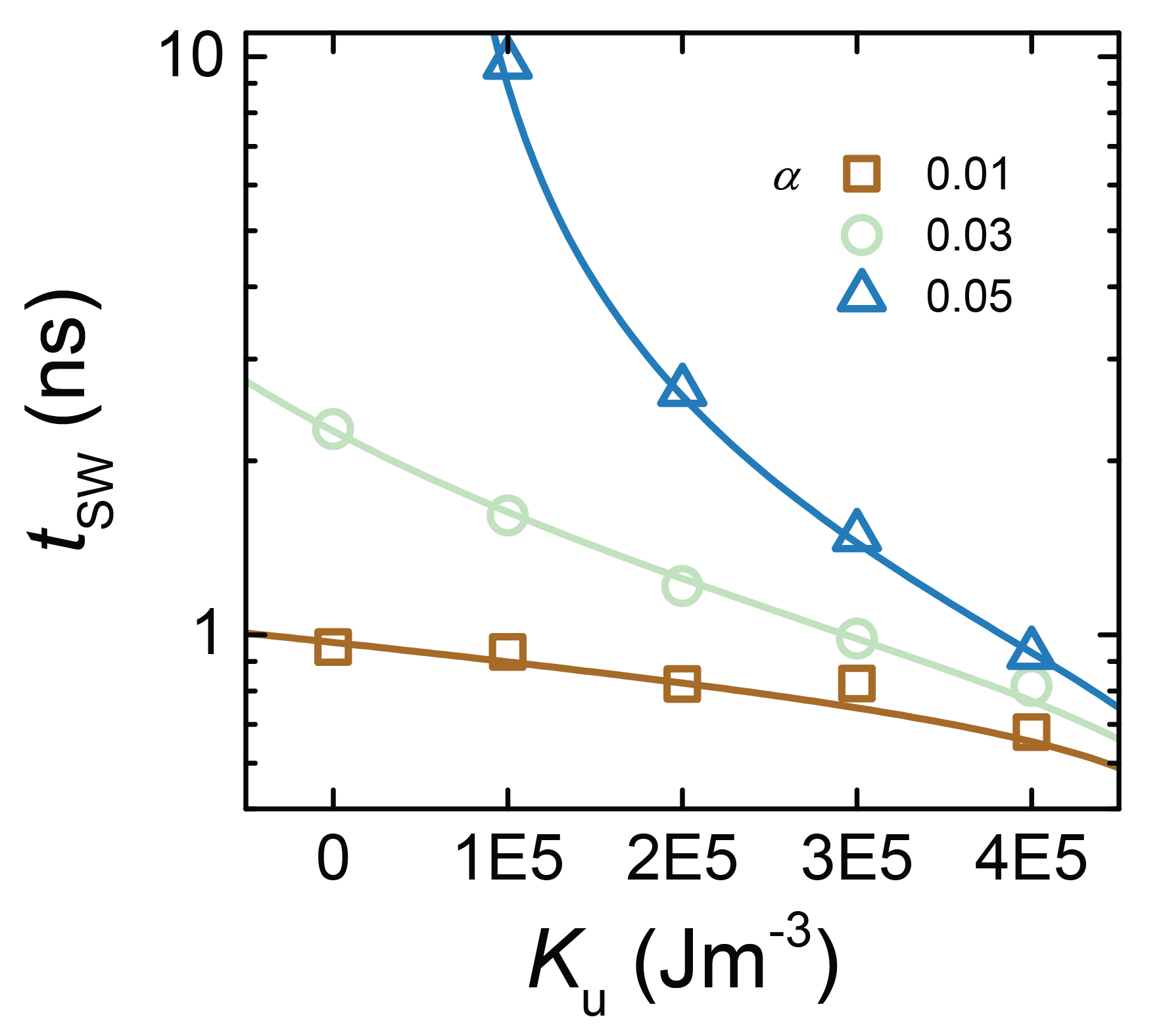}
\caption{\label{fig: 5} Anisotropy constant $K_u$-dependent switching speed at different damping constants at $J_{SOT} = 30$ MA/cm\textsuperscript{2} and $\phi_0 = 63^\circ$. Solid-lines represent calculation using Eqn. (\ref{eqn: tSW}).}
\end{figure}

Fig. \ref{fig: 5} shows the $t_{SW}$-$K_u$ dependence for different damping constants $\alpha = 0.01$, $0.03$ and $0.05$ at a fixed $\phi_0 = 63^\circ$. As shown in the plot, increasing $K_u$ leads to a monotonic reduction of the switching time. For SOT-MRAM applications, a large damping constant is usually considered unfavorable as it requires higher current to switch the magnetization. With $K_u$ reduction, however, a larger damping constant exhibits a significantly greater speed-up of $t_{SW}$, which is decreased from $\sim9$ ns at $K_u = 1\times10^5$ Jm\textsuperscript{-3} to $\sim0.9$ ns at $K_u = 4\times10^5$ Jm\textsuperscript{-3}. This can be understood from the switching timescale $(\gamma_0 H_T)^{-1}$. At higher damping, the magnetization dynamics occurs closer to the critical condition under fixed current density and $K_u$, and hence the energy supplied by SOT is largely dissipated by damping. Increasing $K_u$ moves the dynamical system further away from the stability threshold, allowing the magnetization excitation to grow more rapidly.

\begin{figure*}[h]
\includegraphics[scale = 0.7]{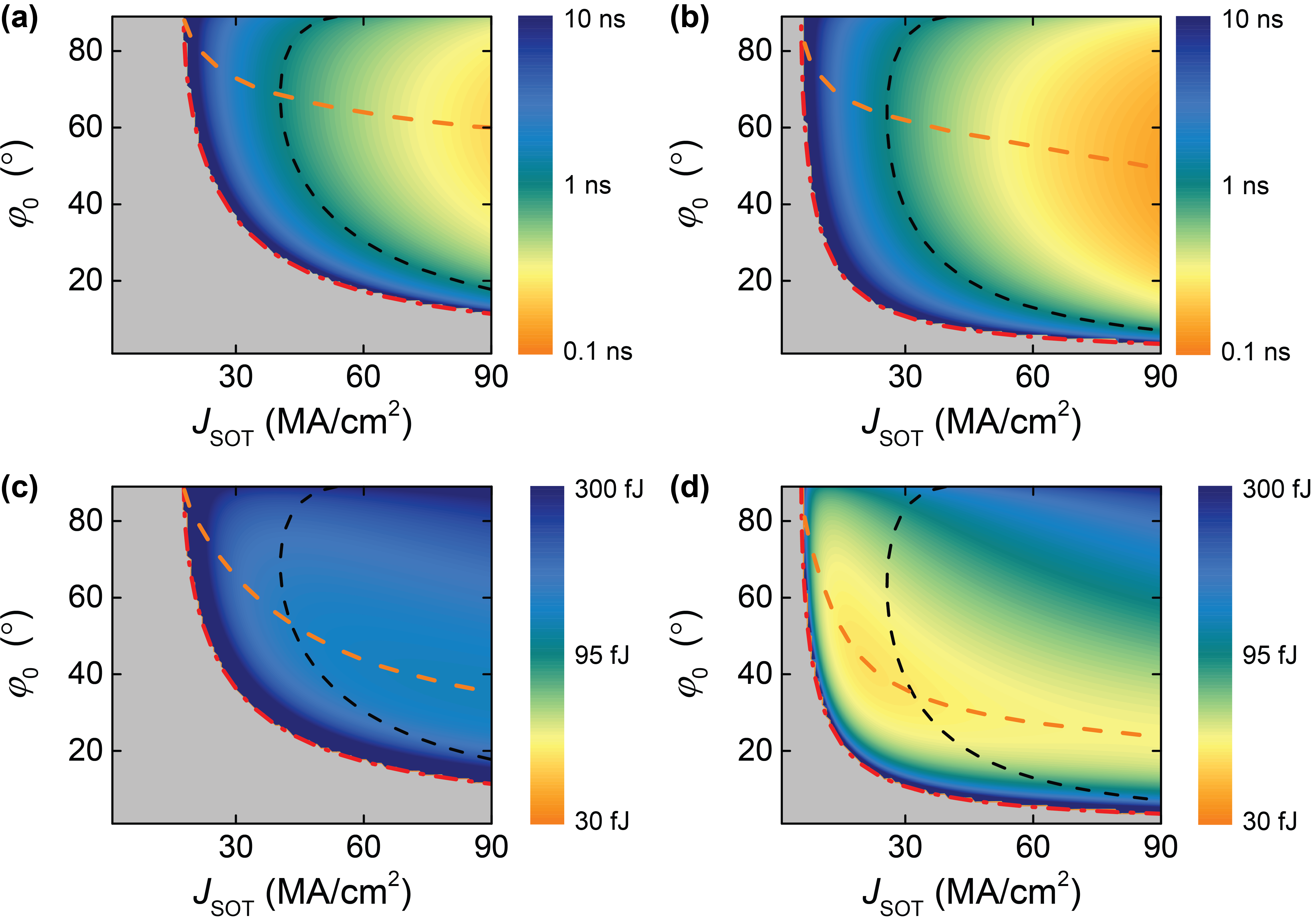}
\caption{\label{fig: 4} Analytical type-XY switching dynamics map at $K_u = 0$ Jm\textsuperscript{-3} (a) and $K_u = 4\times10^5$ Jm\textsuperscript{-3}(b). Corresponding write energy map at $K_u = 0$ Jm\textsuperscript{-3} (c) and $K_u = 4\times10^5$ Jm\textsuperscript{-3}(d). }
\end{figure*}

Next, the angular dependence of switching speed at different $K_u$ is investigated. The switching dynamics maps similar to Fig. \ref{fig: 1}(c) from Eqn. (\ref{eqn: tSW}) are presented in Fig. \ref{fig: 4}(a) and (b) for $K_u = 0$ and $4\times10^5$ Jm\textsuperscript{-3}, respectively. The red dashed line in each figure marks the critical current density from Eqn. (\ref{eqn: Jc0}). The black dashed line marks the $t_{SW} = 1$ ns contour, agreeing with the trend from macrospin simulation. In the sub-nanosecond regime, some detailed oscillatory dynamics are not captured by Eqn. (\ref{eqn: tSW}), which could be related to the saddle point and unstable center in the dynamical system. The orange dash line in each panel represents the optimal angle $\phi_0$, defined at which the $t_{SW}$ is minimized for fixed $J_{SOT}$. For small current density just above critical current, optimal angle is close $90^\circ$, indicating destabilization by parallel SOT component is more important for the switching. As current increases, the optimal $\phi_0$ shifts towards smaller angle due to $\tau_0$ reduction by the transverse SOT component, but remains greater than $45^\circ$. With increasing $K_u$, the optimal $\phi_0$ is reduced by around $10^\circ$ at large $J_{SOT}$, mainly because $K_u$ relaxes the switching threshold and makes $\tau_0$ relatively more important for the SOT dynamics.

While $t_{SW}$ represents SOT switching speed, it is also relevant to the write operation energy for SOT device. Intrinsically, the energy consumption is linearly proportional to the switching time for fixed current density and should follows the angular dependence of the switching dynamics. However, because of type-XY MTJ's elliptical shape, rotating $\phi_0$ enables the change of SOT bus geometry and hence SOT bus resistance $R_{SOT}$. For our analysis, the write energy is calculated as $I_{SOT}^2(R_{SOT} + R_{path})t_{SW}$, where the SOT current $I_{SOT}$ is calculated by assuming an extremely scaled SOT bus that fits tightly to the edge of the FM nanopillar in the direction transverse to the current flow \cite{imec_extreme_scaling}. In addition, we assume a write path resistance of $2\,\mathrm{k\Omega}$, estimated based on ref. \cite{imec_R_macro}. As expected, at $K_u = 0$ Jm\textsuperscript{-3} in Fig. \ref{fig: 4}(c), much a higher write energy is required to enables SOT switching than at $K_u = 4\times 10^5$ Jm\textsuperscript{-3} shown in Fig. \ref{fig: 4}(d). Comparing to the optimal angle for switching speed, the angle minimizing the write energy is shifted towards type-X configuration because the cross-section area of the current path reduces with $\phi_0$. The difference between optimal angle for $E_{SW}$ and $t_{SW}$ is observed as large as $\sim20^\circ$. Under fixed SOT current density, this angle difference is larger for greater OOP anisotropy again because larger $K_u$ allows for more type-X configuration to be utilized to achieve same switching speed, highlighting a potential design choice needs to be considered.

\begin{figure*}[h]
\includegraphics[scale=0.7]{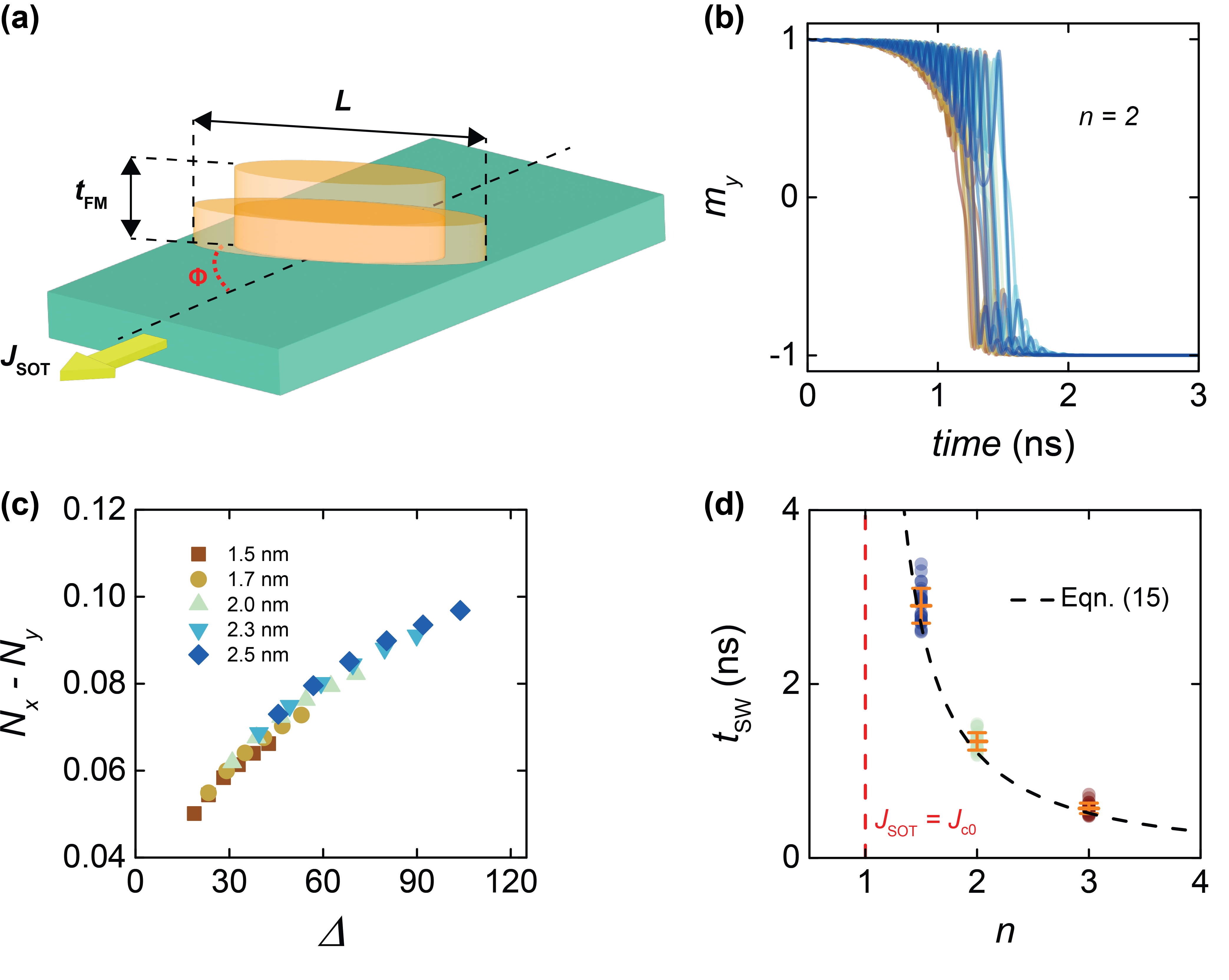}
\caption{\label{fig: 6} (a) Schematic illustration of free layer nanopillar size change. (b) Micromagnetic switching trajectories of different pillar sizes under normalized SOT current density $n = 2$. (c) Numerically extracted demagnetization factors vs. thermal stability for different pillar sizes. (d) Characteristic switching time $t_{SW}$ from micromagnetic simulation vs. normalized SOT current density $n = J_{SOT}/J_{c0}$. In comparison, Eqn. (\ref{eqn: tSW simple}) is plotted while fixing $N_x-N_y = 0.073$.}
\end{figure*}

\subsection{\label{sec:level2}Type-XY switching at different nanopillar size}
So far all the analysis are conducted under fixed MTJ size. However, since the thermal stability depends on the shape anisotropy, it would be helpful to examine how the nanopillar size variation affects type-XY swiching behavior and whether the analysis above can be still be applied. In the following, we fix the canted angle $\phi_0 = 45^\circ$ and the pillar width $W = 30$ nm, while change pillar length $L$ and thickness $t_{FM}$ as illustrated in Fig. \ref{fig: 6}(a). In simulations, five thickness 1.5 nm, 1.7 nm, 2 nm, 2.3 nm and 2.5 nm are considered. As for the length, it varies from 70 nm to 120 nm. Micromagnetic simulations are conducted to extract demagnetization factors as well as switching trajectories.

Since each pillar size corresponds to its unique thermal stability, it is unfair to compare the switching speed at the same SOT current density. Therefore, we first calculate the analytical critical current density $J_{c0}$ using Eqn. (\ref{eqn: Jc0}) and set $J_{SOT} = nJ_{c0}$ with $n>1$ for each pillar size. A group of switching trajectories for $n = 2$ is plotted in Fig. \ref{fig: 6}(b). Notably, all the trajectories begin with precessional dynamics that consumes the major portion of the total switching time despite having variation in exact moment crossing $m_y=0$. 

To analyze the switching speed of different free layer size, we assume $H_{k\perp} \gg H_{xy}$ and $N_z\approx 1$ so that characteristic switching time in Eqn. (\ref{eqn: tSW}) is simplified into
\begin{equation}
    t_{SW}\approx \frac{2}{\gamma_0(n-1)\alpha(M_s-2K_u/\mu_0M_s)}\ln\left(\frac{2\sqrt{2}}{\alpha n}\sqrt{\frac{M_s(N_x - N_y)}{M_s-2K_u/\mu_0M_s}}\right)
    \label{eqn: tSW simple}
\end{equation}
The demagnetization factor difference $N_x - N_y$ is numerically extracted from micromagnetic simulation and has a mean value of $0.073\pm0.012$ in the range of geometries being studied (Fig. \ref{fig: 6}(c)). With mean $N_x - N_y$ substituted into Eqn. (\ref{eqn: tSW simple}), the equation matches well with the moment $m_y$ crosses 0 under different normalized SOT current density, as illustrated in Fig. \ref{fig: 6}(d). This results suggest that our analysis of characteristic can be adopted to studied MTJ pillar sizes, even though the equations are derived from macrospin model.

\begin{figure*}[h]
\includegraphics[scale=0.85]{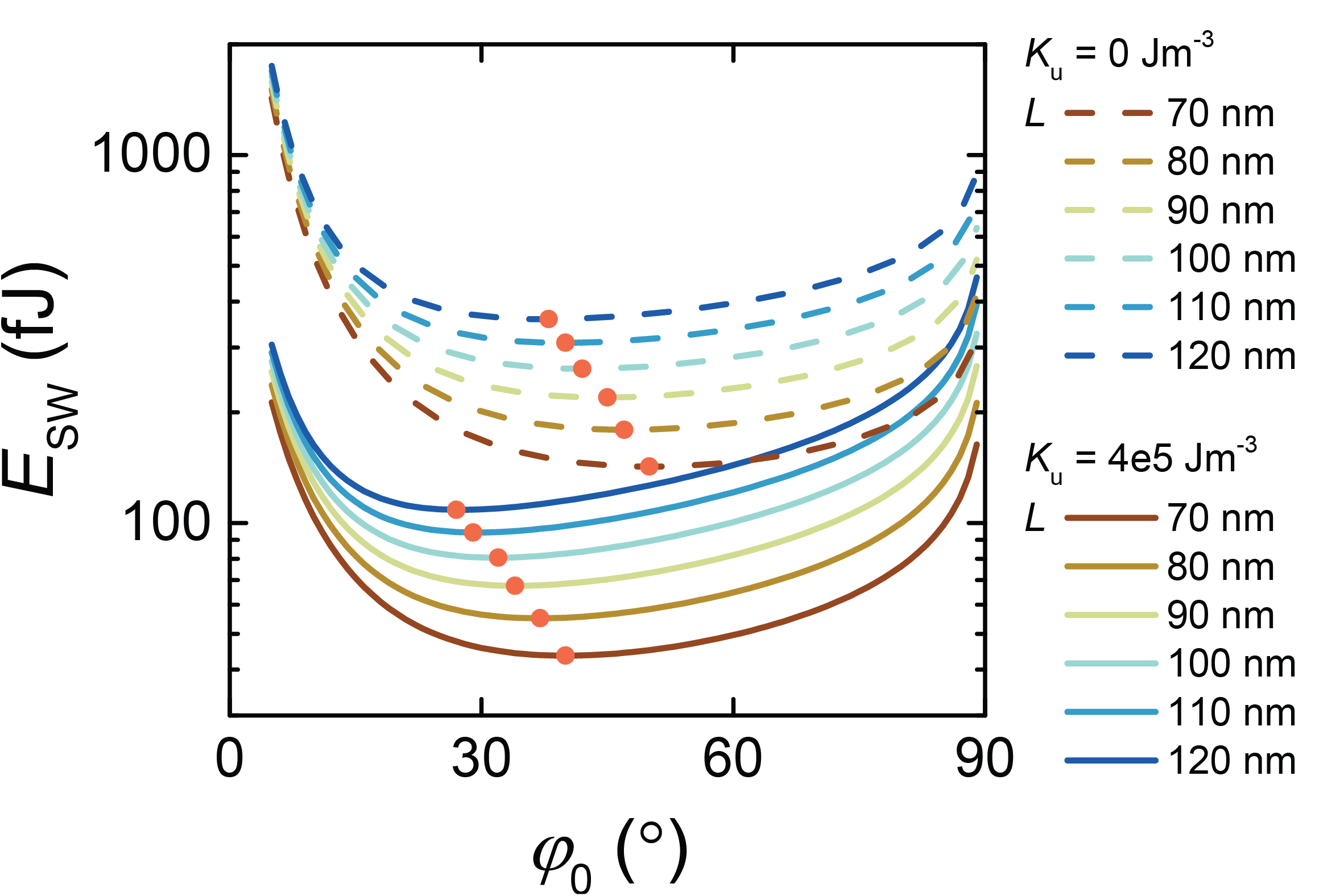}
\caption{\label{fig: 7} Comparison of switching energy $E_{SW}$ with and without OOP anisotropy at different FM nanopillar length. Red dots indicate the minimal energy $E_{opt.}$ required to switch the magnetization. The switching time $t_{SW}$ is fixed at $0.5$ ns.}
\end{figure*}

In addition, the write energy corresponding to different canting angles is computed and plotted in Fig. \ref{fig: 7} for the studied device sizes with $K_u = 0$ and $4\times 10^5$ Jm\textsuperscript{-3}. As the in-plane shape anisotropy becomes stronger, greater write energy is required switch the magnetization. Comparing different anisotropy constants, a larger $K_u$ reduces the intrinsic switching threshold, thereby reducing the energy consumption.
The canted angle with the minimum write energy $E_{opt.}$ (red dots) shifts to more type-X like as $L$ increases. At larger $K_u$, the overall optimal canted angle shifts towards lower value even more because $K_u$ makes the parallel destabilization component of SOT less a bottleneck to SOT switching speed.

\subsection{\label{sec:level2}Inclusion of field-like torque}
While DLT is commonly recognized as the main driving force of SOT switching, field-like torque (FLT) can also play non-negligible role in the switching dynamics. Previous studies show that a positive FLT-to-DLT ratio can promote SOT switching \cite{FLT_1}, while a negative ratio may hinder switching by inducing oscillatory and back-hopping dynamics \cite{FLT_2,FLT_3}. Such oscillatory and back-hopping regimes have been identified in switching phase diagrams for type-X and near-type-X configurations for small nanopillars \cite{CFP,KMC}. 

\begin{figure*}[h]
\includegraphics[scale=0.8]{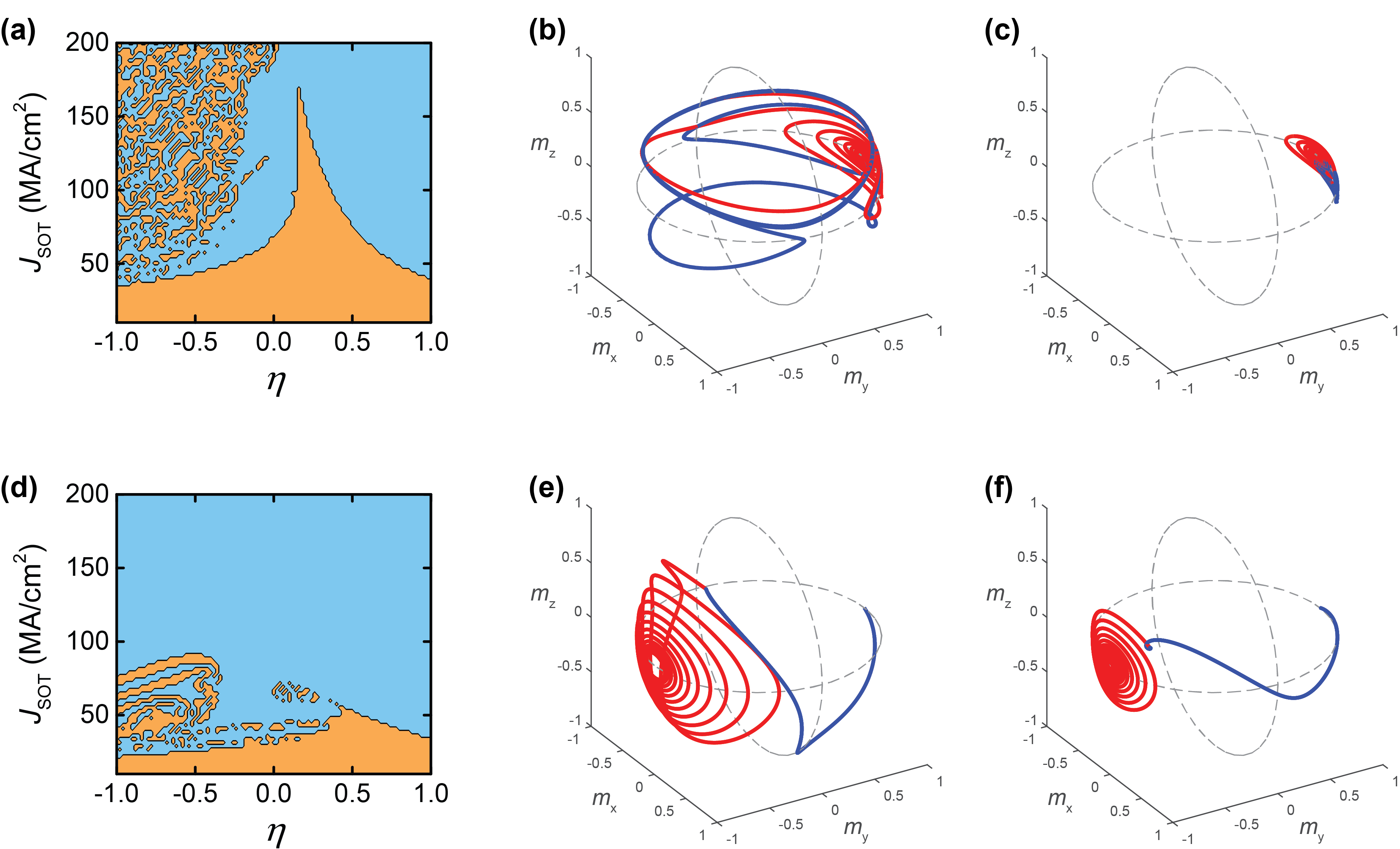}
\caption{\label{fig: 8} (a) Switching phase diagram at $\phi_0 = 24^\circ$ at $K_u = 0$ Jm\textsuperscript{-3}. (b) Typical random switching trajectory with negative FLT-to-DLT ratio. (c) Typical trajectory in the subcritical regime with positive FLT-to-DLT ratio . (d) Switching phase diagram at $\phi_0 = 24^\circ$ at $K_u = 4.5\times10^5$ Jm\textsuperscript{-3}. OOP anisotropy modified switching at negative (e) and positive (f) FLT-to-DLT ratio.}
\end{figure*}

Following the conventional expression, $\bm{\tau}_{FLT} = \gamma_0\eta H_{SH}\bm{m}\times\bm{\sigma}$ is added to Eqn. (\ref{eqn: LLG_sphere}), where $\eta$ defines the FLT-to-DLT ratio. During the simulation, the magnetization is initialized at $m_y = 1$, and an SOT pulse of 1 ns is applied before the magnetization relaxes freely for another 4 ns. All the simulations are performed under a fixed canted angle of $24^\circ$. The switching phase diagrams are depicted in Fig. \ref{fig: 8}.

In Fig. \ref{fig: 8}(a)-(c), the anisotropy $K_u = 0$ Jm\textsuperscript{-3} is assumed. When $\eta>0$, the SOT switching is either prohibited (orange) or deterministic (blue). For $\eta < 0$, however, the SOT phase diagrams contain areas of random switching, similar to previous reports of type-X SOT switching \cite{KMC,CFP}. We select two typical points on the phase diagram and plot their trajectories in Fig. \ref{fig: 8}(b) and (c). The trajectories colored in blue correspond to the 1 ns SOT pulse and in red during relaxation. In Fig. \ref{fig: 8}(b) where $\eta = -0.4$ and $J_{SOT} = 90$ MA/cm\textsuperscript{2}, the random switching occurs because of a limit cycle in the LLG dynamics. As for $\eta = 0.3$ and $J_{SOT} = 80$ MA/cm\textsuperscript{2}, the SOT is insufficient to overcome the intrinsic damping; therefore, switching does not occur. 

As $K_u$ is increased to $4.5\times10^5$ Jm\textsuperscript{-3}, a dramatic change in the magnetization dynamics appears so as the switching phase diagram. First, the non-switching region at low current density shrinks as expected due to reduced critical current density. More interestingly, for $\eta < 0$, the random switching regime also shrinks significantly. This could be understood qualitatively from the switching dynamics. As $K_u$ increases, the limit cycle in Fig. \ref{fig: 8}(b) shifts up to the +$z$ direction and eventually annihilates. Then, a new torque-balanced position at $m_y < 0$ develops as shown in Fig. \ref{fig: 8}(e), facilitating deterministic switching ( $\eta = -0.4$, $J_{SOT} = 90$ MA/cm\textsuperscript{2}). Deterministic switching also occurs at the same SOT and $\eta$ in Fig. \ref{fig: 8}(c) due to reduced threshold (Fig. \ref{fig: 8}(f)). These results show that $K_u$ not only modifies the switching threshold but also reconstructs the nonlinear dynamical states, suppressing the limit-cycle regime and promoting deterministic switching.

\section{\label{sec:level1}Conclusion}
In this work, we investigated type-XY SOT switching from a dynamical-systems perspective, with particular emphasis on the role of the OOP anisotropy constant $K_u$. By linearizing the LLG equation around the easy-axis torque-balanced position, analytical expressions for the critical current density and characteristic switching time are obtained. Our analysis shows that the parallel type-Y component of the spin polarization primarily controls the local stability of the initial torque-balanced position, whereas the transverse type-X component modifies the transient trajectory and helps to reduce $t_{SW}$. The angular dependence shows the intrinsic trade-off between reducing $J_{c0}$ and $\tau_0$. Our analysis further reveals that increasing OOP anisotropy $K_u$ reduces both $J_{c0}$ and $\tau_0$ simultaneously, overcoming their intrinsic trade-off while preserving device thermal stability within the investigated anisotropy range. The resulting improvement becomes more pronounced at larger damping constants, suggesting $K_u$ optimization may be a helpful tuning knob along with damping optimization for device application. Using micromagnetic simulations, different device sizes and thermal stability are examined. The results agree closely with the analytical model. Finally, we examined the influence of FLT on the nonlinear switching dynamics. In addition to modifying the switching threshold, $K_u$ restructures the dynamical states of the system. In particular, increasing $K_u$ suppresses the random switching regime and promotes the emergence of switching trajectories that deterministically switch to the reversed state. These results demonstrate that OOP anisotropy serves as an effective control parameter for the type-XY SOT dynamics and should be an important material parameter for future SOT-MRAM device engineering.

\begin{acknowledgments}
Some of the computing for this project was performed on the Sherlock cluster. This work was supported in part by the National Science Foundation and industry partners under Grant No. 2328804 in the Future of Semiconductors (FuSe) program, Grant No. 2345655 in the Partnerships for Innovation (PFI) program, Grant No. 2314591 in the ACED Fab program, and in part by the Stanford Nonvolatile Memory Technology Research Initiative (NMTRI) Affiliates program. SXW also acknowledges support from Samsung Electronics and Tokyo Electron.
\end{acknowledgments}

\appendix

\section{Shifted torque-balance points under SOT}
\begin{figure}[h]
    \centering
    \includegraphics[scale=0.85]{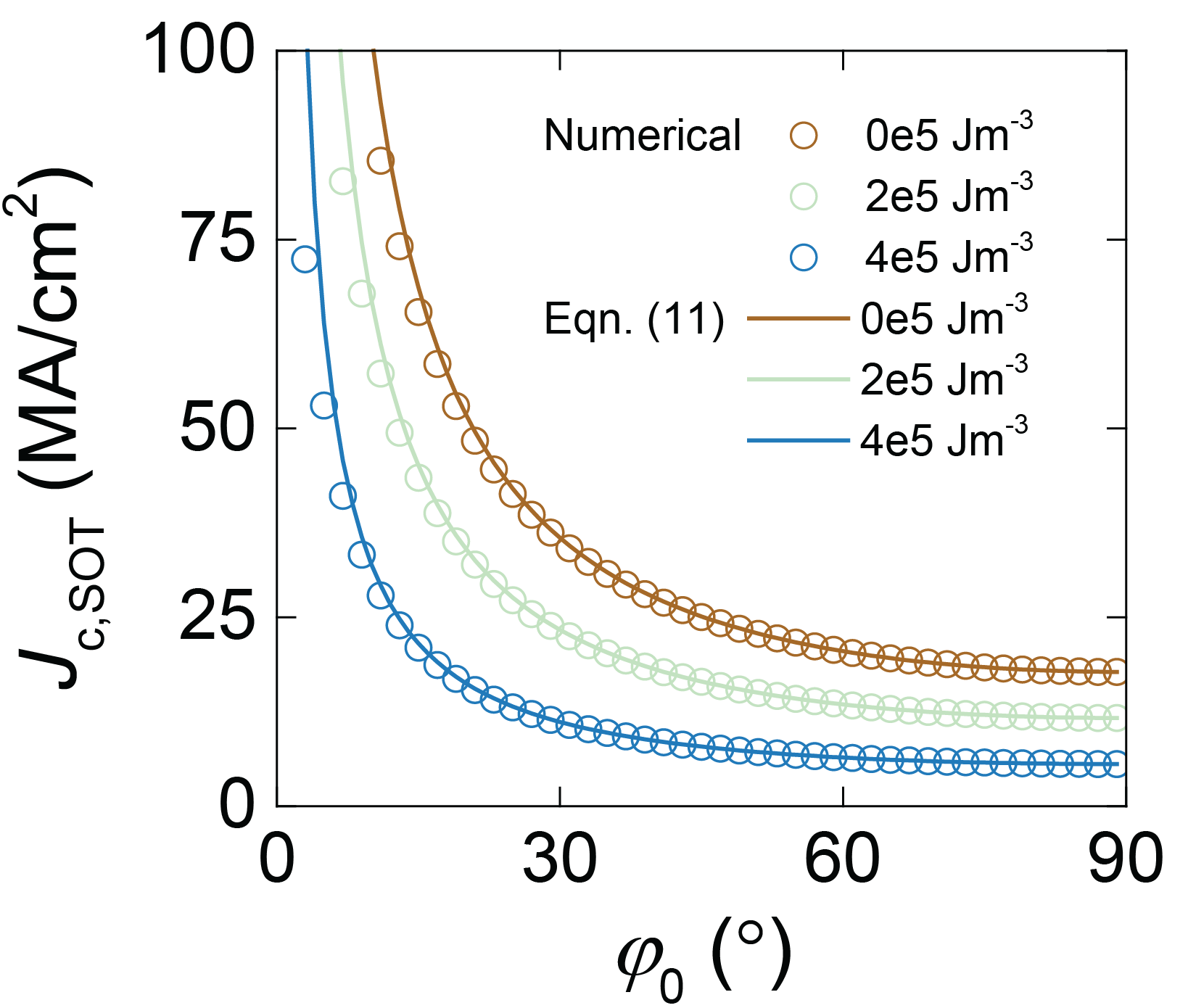}
    \caption{\label{fig: a0} Comparison between numerically extracted critical current density and Eqn. (\ref{eqn: Jc0}).}
\end{figure}

The complete LLG dynamics under type-XY SOT is described by Eqn. (\ref{eqn: LLG_sphere}) in the main text. The time-derivatives $\dot{\theta} = \dot{\phi} = 0$ at the shifted torque-balance points ($\theta^\ast$, $\phi^\ast$). Therefore, Eqn. (\ref{eqn: LLG_sphere}) reduces to
\begin{equation}
    \left\{\begin{array}{ccc}
        M_s(N_y - N_x)\sin\theta^\ast\sin2\phi^\ast - 2H_{SH}\cos\theta^\ast\cos(\phi^\ast+\phi_0) &= & 0,\\
        \left(\frac{2K_u}{\mu_0M_s} - M_s(N_z - N_x\cos^2\phi^\ast - N_y\sin^2\phi^\ast)\right)\sin2\theta^\ast - 2H_{SH}\sin(\phi^\ast + \phi_0) &= & 0.
    \end{array}\right.
    \label{eqn: TBP}
\end{equation}
Solving Eqn. (\ref{eqn: TBP}) analytically for ($\theta^\ast$, $\phi^\ast$) is inconvenient. Instead, we numerically solve the shifted position using Newton's method, starting initially from ($\pi/2$, $\pi/2$). After obtaining the numerical solutions, we substitute them back in the Jacobian matrix of Eqn. (\ref{eqn: LLG_sphere}) and look for the current density at which trace of the Jacobian changes sign. In Fig. \ref{fig: a0}, the numerically extracted current density with the parallel spin approximation in Eqn. (\ref{eqn: Jc0}) at $\alpha = 0.03$ and different $K_u$. General agreement can be found for large angle $(>15^\circ)$. 

\section{Analytical solution to the linearized equation}
For conciseness, denote $s  = \gamma_0t/(1+\alpha^2)$, $H_{SH\parallel} = H_{SH}\sin\phi_0$ and $H_{SH\perp} = H_{SH}\cos\phi_0$. The linearized equations for perturbation $\delta\theta$ and $\delta\phi$ are solved by diagonalizing the system,
\begin{equation}
    M = \left[\begin{array}{cc}
        M_{11} & M_{12} \\
        M_{21} & M_{22}
    \end{array}\right] = \left[\begin{array}{cc}
        \alpha H_{k\perp} + H_{SH\parallel} & H_{xy} - \alpha H_{SH\parallel} \\
        -H_{k\perp} + \alpha H_{SH\parallel} & \alpha H_{xy} + H_{SH\parallel}
    \end{array}\right],
\end{equation}
resulting two eigenvalues $\mu_{\pm} = \frac{1}{2}[\alpha(H_{k\perp} + H_{xy}) \pm i\Omega]$. The scaled oscillation frequency $\Omega = \sqrt{4\mathrm{det}(M) - \mathrm{Tr}(M)^2}$ in the unit of magnetic field represents the intrinsic oscillation around the initial torque balanced position and it is proportional to the frequency of local precession
\begin{equation}
    \Omega = \frac{(1+\alpha^2)\omega}{\gamma_0} =  \sqrt{4(1+\alpha^2)(H_{xy}H_{k\perp} + H_{SH}^2\sin^2{\phi_{0}}) - H_T^2}.
\end{equation}

In the absent of the transverse spin polarization, the solution to the linearized dynamics is an exponentially growing (or decaying) oscillation \cite{JZS}. The transverse component introduces a drifting of the magnetization away from its equilibrium, so it's necessary to find the eigendirections of the system,
\begin{equation}
    \bm{v}_{\pm} = \left[\begin{array}{c}
         M_{12}  \\
         \mu_{\pm} - M_{11} 
    \end{array}\right] = \left[\begin{array}{c}
         H_{xy} - \alpha H_{SH\parallel}  \\
         \frac{1}{2}(\alpha(H_{xy} - H_{k\perp}) \pm i\Omega) 
    \end{array}\right].
\end{equation}
Diagonalizing the linear system by transformation matrix $U = [\bm{v}_+, \bm{v}_-]$,
\begin{equation}
    \frac{d}{ds}\left[\begin{array}{c}
         \delta\tilde{\theta}  \\
         \delta\tilde{\phi}
    \end{array}\right] = \left[\begin{array}{cc}
        \mu_+ &  \\
         & \mu_-
    \end{array}\right]\left[\begin{array}{c}
         \delta\tilde{\theta}  \\
         \delta\tilde{\phi}
    \end{array}\right] + \left[\begin{array}{c}
         \tilde{b}_+  \\
          \tilde{b}_-
    \end{array}\right],
    \label{eqn: LLG_eigen}
\end{equation}
where
\begin{equation*}
    \left[\begin{array}{c}
         \delta\tilde{\theta}  \\
         \delta\tilde{\phi}
    \end{array}\right] = U^{-1}\left[\begin{array}{c}
         \delta\theta  \\
         \delta\phi
    \end{array}\right],
\end{equation*}
and
\begin{equation*}
    \tilde{b}_+ = \tilde{b}_-^\ast = \frac{H_{SH\perp}}{i\Omega(\alpha H_{SH\parallel} - H_{xy})}\left(\frac{\alpha^2}{2}(H_{xy} - H_{k\perp}) - \frac{\alpha}{2}i\Omega + H_{xy} - \alpha H_{SH\parallel}\right),
\end{equation*}
the equations in (\ref{eqn: LLG_eigen}) are decoupled so that the general solution can be found
\begin{equation}
    \left\{\begin{array}{ccc}
         \delta\theta(s)& = & (H_{xy}-\alpha H_{SH\parallel})\left(\displaystyle\frac{\tilde{b}_+}{\mu_+}(e^{\mu_+s} - 1) + \displaystyle\frac{\tilde{b}_-}{\mu_-}(e^{\mu_-s} - 1)\right)\\
         \delta\phi(s)& = & \displaystyle\frac{\alpha(H_{xy} - H_{k\perp}) + i\Omega}{2}\displaystyle\frac{\tilde{b}_+}{\mu_+}(e^{\mu_+s} - 1) + \displaystyle\frac{\alpha(H_{xy} - H_{k\perp}) - i\Omega}{2}\displaystyle\frac{\tilde{b}_-}{\mu_-}(e^{\mu_-s} - 1)
    \end{array}\right.
    \label{eqn: general solution}
\end{equation}
The exponential components $\exp(\mu_{\pm}s)$ represent the growing (decaying) oscillation near the equilibrium at $(\theta^\ast, \phi^\ast) = (\pi/2,\pi/2)$ due to the spin polarization parallel to the easy axis, which can be written explicitly as $\exp(\mu_\pm s) = \exp(Ts/2)[\cos(\Omega s/2)\pm i\sin(\Omega s/2)]$. The coefficient $T = \alpha(H_{xy} + H_{k\perp}) + 2H_{SH\parallel}$ defines the type-XY critical switching condition as discussed in the main text.
The constant bias represents the \textit{drifting} due to the transverse component. Denoting $A_\theta = (H_{xy} - \alpha H_{SH\parallel})\tilde{b}_+/\mu_+$ and $A_\phi = [\alpha(H_{xy} - H_{k\perp}) + i\Omega]\tilde{b}_+/2\mu_+$, the coefficients in Eqn. (\ref{eqn: solution}) are matched to the effective fields,
\begin{equation}
    \begin{array}{cccc}
        A = & 2\mathrm{Re}\{A_\theta\} &=& \displaystyle\frac{H_{SH\perp}H_{xy}}{(1+\alpha^2)(H_{xy}H_{k\perp} + H_{SH\parallel}^2)}, \\
        B = & 2\mathrm{Im} \{A_\theta\} &= &\displaystyle\frac{H_{SH\perp}(2H_{xy}H_{SH\parallel} - \alpha H_{k\perp}H_{xy} - 2\alpha H_{SH\parallel}^2 + \alpha H_{xy}^2)}{(1+\alpha^2)(H_{xy}H_{k\perp} + H_{SH\parallel}^2)\Omega},\\
        C = & 2\mathrm{Re} \{A_\phi\} &=& -\displaystyle\frac{H_{SH\perp}H_{SH\parallel}}{(1+\alpha^2)(H_{xy}H_{k\perp} + H_{SH\parallel}^2)}, \\
        D = &2\mathrm{Im}\{ A_\phi\} &=& \displaystyle\frac{H_{SH\perp}[2H_{k\perp}H_{xy} - \alpha H_{SH\parallel}(H_{k\perp}+H_{xy})]}{(1+\alpha^2)(H_{xy}H_{k\perp} + H_{SH\parallel}^2)\Omega}.
    \end{array}
    \label{coefficients}
\end{equation}
The solution to the linearized LLG equation is then obtained by substituting the coefficients into the Eqn. (\ref{eqn: solution}).

\section{Characterisitic switching time $t_{SW}$}
Upon substituing coefficients from Eqn. (\ref{coefficients}) to Eqn. (\ref{eqn: solution}), the approximate solution of $m_y$ becomes
\begin{eqnarray}
    m_y &\simeq& 1 - \frac{A^2+C^2}{2}\left(e^{rt/2}\cos\frac{\omega t}{2} - 1\right)^2 - \frac{B^2+D^2}{2}e^{rt}\sin^2\frac{\omega t}{2} \nonumber
    \\
    & & - \frac{AB+CD}{2}(e^{rt} - e^{rt/2})\sin{\omega t},
    \label{eqn: linearized analytical}
\end{eqnarray}
which tracks the magnetization dynamics in the limit of $t\to0$ by an exponentially growing precession \cite{JZS}. The growing amplitude represents the magnetization's "attempts" to switch. As time progresses, the dynamics evolves into a sharp transition where the linearized equation is no longer accurate because it is still heavily oscillatory. However, it is unnecessary to track exact trajectory. Instead, tracking the growing attempt would suffice to characterize the switching time. Therefore, we simplify Eqn. (\ref{eqn: linearized analytical}) using an ansatz that only captures the exponential growth of the linearized dynamics,
\begin{equation}
    m_y(t) \approx 1 - \frac{B^2 + D^2}{2}e^{rt}.
\end{equation}
The ansatz traces the growth of the linearized dynamics and agrees in general with the non-linear LLG equation. Substituting in the coefficients to find an analytical expression for $m_y(t)\approx 1 - f(H_{k\perp}, H_{xy}, H_{SH}, \phi_0)e^{rt}$, the characteristic switching time becomes
\begin{equation}
    t_{SW} = \frac{1}{r}\ln\left(\frac{1}{f(H_{k\perp},H_{xy},H_{SH},\phi_0)}\right),
\end{equation}
where
\begin{eqnarray}
    f =& \displaystyle\frac{H_{SH\perp}^2}{2(H_{k\perp}H_{xy}+H_{SH\parallel}^2)^2\Omega^2}&[(\alpha H_{SH\parallel}(H_{k\perp}+H_{xy})-2H_{k\perp}H_{xy})^2 +\nonumber \\
    & &(2H_{xy}H_{SH\parallel} - \alpha(H_{k\perp}H_{xy} + 2H_{SH\parallel}^2 - H_{xy}^2))^2].
\end{eqnarray}

To further simplify the expression, $\alpha$-small terms and spin torque related terms are dropped, assuming that magnitude of the spin torque is much smaller than the OOP anisotropy field. The switching time is then simplified into the expression in the main text
\begin{equation}
    t_{SW}\approx\frac{1}{r}\ln\left(\frac{\sqrt{2H_{xy}H_{k\perp}}}{H_{SH\perp}}\right).
\end{equation}

\section{Comparison to micromagnetic simulation}
\begin{figure}[h]
\includegraphics[scale=0.85]{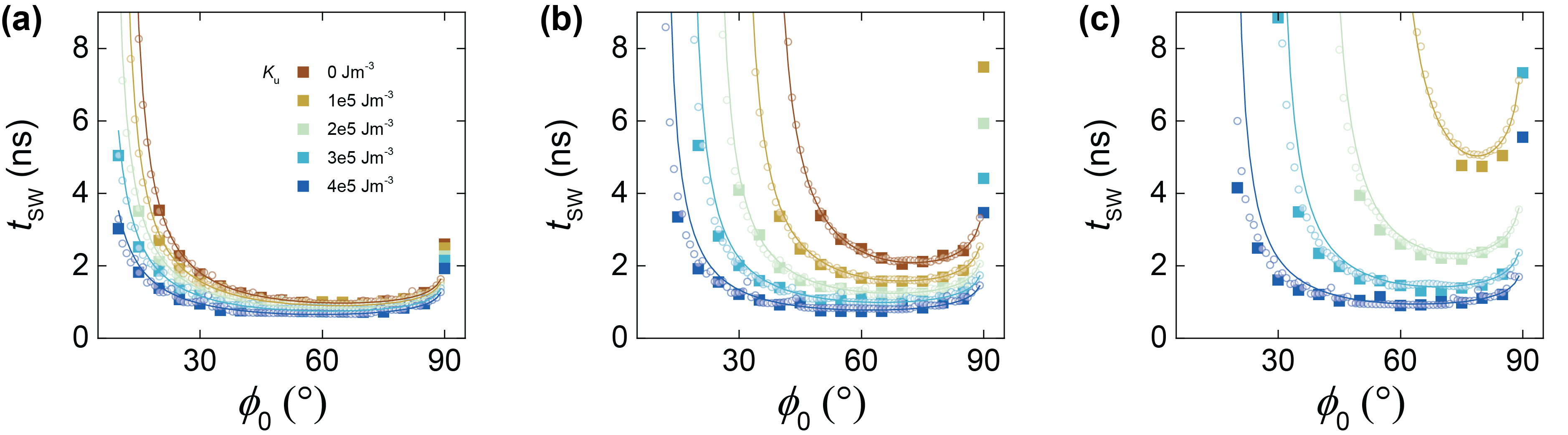}
\caption{\label{fig: a2} Comparison between micromagnetic simulation (solid squares), macrospin model (empty circles), and analytical expression from Eqn. (\ref{eqn: tSW}) (solid lines) at $\alpha = 0.01$ (a), $\alpha = 0.03$ (b) and $\alpha = 0.05$ (c).}
\end{figure}

Additional micromagnetic simulations are conducted at different canted angle and the results match well with the macrospin model and analytical equation, suggesting that MTJ of $30\times90\times2$ nm\textsuperscript{3} is within the single spin approximation range. The simulation results are presented in Fig. \ref{fig: a2}(a)-(c).

\nocite{*}

\bibliography{apssamp}

@article{SHE_1,
  title={{Spin Hall effect}},
  author={Hirsch, JE},
  journal={Physical Review Letters},
  volume={83},
  number={9},
  pages={1834},
  year={1999},
  publisher={APS}
}

@article{SHE_2,
  title={{Spin Hall effects in metals}},
  author={Hoffmann, Axel},
  journal={IEEE Transactions on Magnetics},
  volume={49},
  number={10},
  pages={5172--5193},
  year={2013},
  publisher={IEEE}
}

@article{REE_1,
  title={{Current-driven spin torque induced by the Rashba effect in a ferromagnetic metal layer}},
  author={Mihai Miron, Ioan and Gaudin, Gilles and Auffret, St{\'e}phane and Rodmacq, Bernard and Schuhl, Alain and Pizzini, Stefania and Vogel, Jan and Gambardella, Pietro},
  journal={Nature Materials},
  volume={9},
  number={3},
  pages={230--234},
  year={2010},
  publisher={Nature Publishing Group UK London}
}

@article{REE_2,
  title={{Perpendicular switching of a single ferromagnetic layer induced by in-plane current injection}},
  author={Miron, Ioan Mihai and Garello, Kevin and Gaudin, Gilles and Zermatten, Pierre-Jean and Costache, Marius V and Auffret, St{\'e}phane and Bandiera, S{\'e}bastien and Rodmacq, Bernard and Schuhl, Alain and Gambardella, Pietro},
  journal={Nature},
  volume={476},
  number={7359},
  pages={189--193},
  year={2011},
  publisher={Nature Publishing Group UK London}
}

@article{OHE_1,
  title={{Orbital torque switching in perpendicularly magnetized materials}},
  author={Yang, Yuhe and Wang, Ping and Chen, Jiali and Zhang, Delin and Pan, Chang and Hu, Shuai and Wang, Ting and Yue, Wensi and Chen, Cheng and Jiang, Wei and others},
  journal={Nature Communications},
  volume={15},
  number={1},
  pages={8645},
  year={2024},
  publisher={Nature Publishing Group UK London}
}

@article{OHE_2,
  title={{Magnetization switching driven by current-induced torque from weakly spin-orbit coupled Zr}},
  author={Zheng, ZC and Guo, QX and Jo, D and Go, D and Wang, LH and Chen, HC and Yin, W and Wang, XM and Yu, GH and He, W and others},
  journal={Physical Review Research},
  volume={2},
  number={1},
  pages={013127},
  year={2020},
  publisher={APS}
}

@article{pMTJ_1,
  title={{A perpendicular-anisotropy CoFeB-MgO magnetic tunnel junction}},
  author={Ikeda, S and Miura, K and Yamamoto, H and Mizunuma, K and Gan, HD and Endo, M and Kanai, Sl and Hayakawa, 062412J and Matsukura, F and Ohno, H},
  journal={Nature Materials},
  volume={9},
  number={9},
  pages={721--724},
  year={2010},
  publisher={Nature Publishing Group UK London}
}

@article{pMTJ_2,
  title={{High efficient spin transfer torque writing on perpendicular magnetic tunnel junctions for high density MRAMs}},
  author={Yoda, Hiroaki and Kishi, Tatsuya and Nagase, Toshihiko and Yoshikawa, Masatoshi and Nishiyama, Katsuya and Kitagawa, Eiji and Daibou, Tadaomi and Amano, Minoru and Shimomura, Naoharu and Takahashi, Shigeki and others},
  journal={Current Applied Physics},
  volume={10},
  number={1},
  pages={e87--e89},
  year={2010},
  publisher={Elsevier}
}

@inproceedings{pMTJ_3,
  title={{Perpendicular-anisotropy CoFeB-MgO based magnetic tunnel junctions scaling down to 1X nm}},
  author={Ikeda, S and Sato, H and Honjo, H and Enobio, ECI and Ishikawa, S and Yamanouchi, M and Fukami, S and Kanai, S and Matsukura, F and Endoh, T and others},
  booktitle={2014 IEEE International Electron Devices Meeting},
  pages={33--2},
  year={2014},
  organization={IEEE}
}

@article{pMTJ_4,
  title={{Shape anisotropy revisited in single-digit nanometer magnetic tunnel junctions}},
  author={Watanabe, K and Jinnai, B and Fukami, S and Sato, H and Ohno, H},
  journal={Nature Communications},
  volume={9},
  number={1},
  pages={663},
  year={2018},
  publisher={Nature Publishing Group UK London}
}

@article{pMCA_Bruno,
  title={{Tight-binding approach to the orbital magnetic moment and magnetocrystalline anisotropy of transition-metal monolayers}},
  author={Bruno, Patrick},
  journal={Physical Review B},
  volume={39},
  number={1},
  pages={865},
  year={1989},
  publisher={APS}
}

@article{iPMA_CoPt,
  title={{Perpendicular magnetic anisotropy caused by interfacial hybridization via enhanced orbital moment in Co/Pt multilayers: Magnetic circular x-ray dichroism study}},
  author={Nakajima, N and Koide, T and Shidara, T and Miyauchi, H and Fukutani, H and Fujimori, A and Iio, K and Katayama, T and N{\`y}vlt, M and Suzuki, Y},
  journal={Physical Review Letters},
  volume={81},
  number={23},
  pages={5229},
  year={1998},
  publisher={APS}
}

@article{iPMA_CoPd,
  title={{Perpendicular magnetic anisotropy in Pd/Co thin film layered structures}},
  author={Carcia, PF and Meinhaldt, AD and Suna, Appl},
  journal={Applied Physics Letters},
  volume={47},
  number={2},
  pages={178--180},
  year={1985},
  publisher={AIP Publishing}
}

@article{pMTJ_SOT_review,
  title={{Roadmap of spin-orbit torques}},
  author={Shao, Qiming and Li, Peng and Liu, Luqiao and Yang, Hyunsoo and Fukami, Shunsuke and Razavi, Armin and Wu, Hao and Wang, Kang and Freimuth, Frank and Mokrousov, Yuriy and others},
  journal={IEEE Transactions on Magnetics},
  volume={57},
  number={7},
  pages={1--39},
  year={2021},
  publisher={IEEE}
}

@article{pMTJ_mirror,
  title={{Switching of perpendicular magnetization by spin-orbit torques in the absence of external magnetic fields}},
  author={Yu, Guoqiang and Upadhyaya, Pramey and Fan, Yabin and Alzate, Juan G and Jiang, Wanjun and Wong, Kin L and Takei, So and Bender, Scott A and Chang, Li-Te and Jiang, Ying and others},
  journal={Nature Nanotechnology},
  volume={9},
  number={7},
  pages={548--554},
  year={2014},
  publisher={Nature Publishing Group UK London}
}

@article{fieldfree_chiral,
  title={{Chiral symmetry breaking for deterministic switching of perpendicular magnetization by spin-orbit torque}},
  author={Wu, Hao and Nance, John and Razavi, Seyed Armin and Lujan, David and Dai, Bingqian and Liu, Yuxiang and He, Haoran and Cui, Baoshan and Wu, Di and Wong, Kin and others},
  journal={Nano Letters},
  volume={21},
  number={1},
  pages={515--521},
  year={2021},
  publisher={ACS Publications}
}

@inproceedings{MHM_1,
  title={{Manufacturable 300mm platform solution for field-free switching SOT-MRAM}},
  author={Garello, Kevin and Yasin, Farrukh and Hody, Hubert and Couet, Sebastien and Souriau, Laurent and Sharifi, Shamin H and Swerts, Johan and Carpenter, Robert and Rao, Sidharth and Kim, Wonsub and others},
  booktitle={2019 Symposium on VLSI Circuits},
  pages={T194--T195},
  year={2019},
  organization={IEEE}
}

@article{MHM_2,
  title={{Field-free switching of magnetic tunnel junctions driven by spin--orbit torques at sub-ns timescales}},
  author={Krizakova, Viola and Garello, Kevin and Grimaldi, Eva and Kar, Gouri Sankar and Gambardella, Pietro},
  journal={Applied Physics Letters},
  volume={116},
  number={23},
  year={2020},
  publisher={AIP Publishing}
}

@article{OOP_torque_CoFeB,
  title={{Spin currents and spin-orbit torques in ferromagnetic trilayers}},
  author={Baek, Seung-heon C and Amin, Vivek P and Oh, Young-Wan and Go, Gyungchoon and Lee, Seung-Jae and Lee, Geun-Hee and Kim, Kab-Jin and Stiles, Mark D and Park, Byong-Guk and Lee, Kyung-Jin},
  journal={Nature Materials},
  volume={17},
  number={6},
  pages={509--513},
  year={2018},
  publisher={Nature Publishing Group UK London}
}

@article{OOP_torque_WTe2_PtTe2,
  title={{Field-free switching of perpendicular magnetization by two-dimensional PtTe2/WTe2 van der Waals heterostructures with high spin Hall conductivity}},
  author={Wang, Fei and Shi, Guoyi and Kim, Kyoung-Whan and Park, Hyeon-Jong and Jang, Jae Gwang and Tan, Hui Ru and Lin, Ming and Liu, Yakun and Kim, Taeheon and Yang, Dongsheng and others},
  journal={Nature Materials},
  volume={23},
  number={6},
  pages={768--774},
  year={2024},
  publisher={Nature Publishing Group UK London}
}

@article{OOP_torque_MnPd3,
  title={{Observation of anti-damping spin-orbit torques generated by in-plane and out-of-plane spin polarizations in MnPd3}},
  author={Dc, Mahendra and Shao, Ding-Fu and Hou, Vincent D-H and Vailionis, Arturas and Quarterman, Paige E and Habiboglu, Ali and Venuti, MB and Xue, Fen and Huang, Yen-Lin and Lee, Chien-Min and others},
  journal={Nature Materials},
  volume={22},
  number={5},
  pages={591--598},
  year={2023},
  publisher={Nature Publishing Group UK London}
}

@inproceedings{OOP_torque_crystal,
  title={{Field-free Rashba-type crystal torque MRAM with high efficiency and thermal stability}},
  author={Huang, Puyang and Yao, Shan and Chen, Aitian and Zhi, Zhenghang and Fu, Chenyi and Zhu, Zheng and Chen, Peng and Wu, Hao and Wu, Di and Peng, Shouzhong and others},
  booktitle={2024 IEEE International Electron Devices Meeting (IEDM)},
  pages={1--4},
  year={2024},
  organization={IEEE}
}

@article{InPlane_benefit,
  title={{Materials requirements of high-speed and low-power spin-orbit-torque magnetic random-access memory}},
  author={Li, Xiang and Lin, Shy-Jay and Dc, Mahendra and Liao, Yu-Ching and Yao, Chengyang and Naeemi, Azad and Tsai, Wilman and Wang, Shan X},
  journal={IEEE Journal of the Electron Devices Society},
  volume={8},
  pages={674--680},
  year={2020},
  publisher={IEEE}
}

@article{TypeY_1,
  title={{Recent progress in spin-orbit torque magnetic random-access memory}},
  author={Nguyen, VD and Rao, S and Wostyn, K and Couet, S},
  journal={npj Spintronics},
  volume={2},
  number={1},
  pages={48},
  year={2024},
  publisher={Nature Publishing Group UK London}
}

@article{TypeY_2,
  title={{Field-free and sub-ns magnetization switching of magnetic tunnel junctions by combining spin-transfer torque and spin-orbit torque}},
  author={Zhang, Chaoliang and Takeuchi, Yutaro and Fukami, Shunsuke and Ohno, Hideo},
  journal={Applied Physics Letters},
  volume={118},
  number={9},
  year={2021},
  publisher={AIP Publishing}
}

@article{TypeY_3,
  title={{Spin-orbit torque driven magnetization switching in W/CoFeB/MgO-based type-Y three terminal magnetic tunnel junctions}},
  author={Isogami, Shinji and Shiokawa, Yohei and Tsumita, Atsushi and Komura, Eiji and Ishitani, Yugo and Hamanaka, Kosuke and Taniguchi, Tomohiro and Mitani, Seiji and Sasaki, Tomoyuki and Hayashi, Masamitsu},
  journal={Scientific Reports},
  volume={11},
  number={1},
  pages={16676},
  year={2021},
  publisher={Nature Publishing Group UK London}
}

@article{TypeX_1,
  title={{A spin-orbit torque switching scheme with collinear magnetic easy axis and current configuration}},
  author={Fukami, Shunsuke and Anekawa, T and Zhang, C and Ohno, H},
  journal={Nature Nanotechnology},
  volume={11},
  number={7},
  pages={621--625},
  year={2016},
  publisher={Nature Publishing Group UK London}
}

@article{TypeXY_canted,
  title={{Field-free type-x spin-orbit-torque switching by easy-axis engineering}},
  author={Liu, Yan-Ting and Huang, Yu-Hao and Huang, Chao-Chung and Li, Yung-Cheng and Cheng, Chih-Lin and Pai, Chi-Feng},
  journal={Physical Review Applied},
  volume={18},
  number={3},
  pages={034019},
  year={2022},
  publisher={APS}
}

@article{MRAM_area,
  title={{Area optimization techniques for high-density spin-orbit torque MRAMs}},
  author={Seo, Yeongkyo and Kwon, Kon-Woo},
  journal={Electronics},
  volume={10},
  number={7},
  pages={792},
  year={2021},
  publisher={MDPI}
}

@article{pMCA_1,
  title={{Giant magnetic anisotropy in tetragonal FeCo alloys}},
  author={Burkert, Till and Nordstr{\"o}m, Lars and Eriksson, Olle and Heinonen, Olle},
  journal={Physical Review Letters},
  volume={93},
  number={2},
  pages={027203},
  year={2004},
  publisher={APS}
}

@article{pMCA_2,
  title={{Perpendicular magnetocrystalline anisotropy in tetragonally distorted Fe-Co alloys}},
  author={Andersson, Gabriella and Burkert, Till and Warnicke, Peter and Bj{\"o}rck, Matts and Sanyal, Biplab and Chacon, Cyril and Zlotea, Claudia and Nordstr{\"o}m, Lars and Nordblad, Per and Eriksson, Olle},
  journal={Physical Review Letters},
  volume={96},
  number={3},
  pages={037205},
  year={2006},
  publisher={APS}
}

@article{pMCA_3,
  title={{Perpendicular magnetic anisotropy induced by tetragonal distortion of FeCo alloy films grown on Pd (001)}},
  author={Winkelmann, Aimo and Przybylski, Marek and Luo, Feng and Shi, Yisheng and Barthel, Jochen},
  journal={Physical Review Letters},
  volume={96},
  number={25},
  pages={257205},
  year={2006},
  publisher={APS}
}

@article{iPMA_origin_1,
  title={{First-principles investigation of the very large perpendicular magnetic anisotropy at Fe/MgO and Co/MgO interfaces}},
  author={Yang, HX and Chshiev, M and Dieny, B and Lee, JH and Manchon, Aurelien and Shin, KH},
  journal={Physical Review B},
  volume={84},
  number={5},
  pages={054401},
  year={2011},
  publisher={APS}
}

@article{iPMA_origin_2,
  title={{Anatomy of perpendicular magnetic anisotropy in Fe/MgO magnetic tunnel junctions: First-principles insight}},
  author={Hallal, A and Yang, HX and Dieny, B and Chshiev, M},
  journal={Physical Review B},
  volume={88},
  number={18},
  pages={184423},
  year={2013},
  publisher={APS}
}

@book{non_linear_magnetization_dynamics,
  title={{Nonlinear magnetization dynamics in nanosystems}},
  author={Bertotti, Giorgio and Mayergoyz, Isaak D and Serpico, Claudio and others},
  year={2009},
  publisher={Elsevier}
}

@article{NE_64kb,
  title={{A 64-kilobit spin--orbit torque magnetic random-access memory based on back-end-of-line-compatible $\beta$-tungsten}},
  author={Huang, Yen-Lin and Song, MingYuan and Lee, Chien-Min and Chen, Yu-Wei and Chiang, Ching-Yu and Chou, Shih-Hsiang and Hsu, Liang-Chao and Liu, Heng-Jui and Chen, Guan-Long and Yang, Shan-Yi and others},
  journal={Nature Electronics},
  volume={8},
  number={9},
  pages={794--802},
  year={2025},
  publisher={Nature Publishing Group UK London}
}

@article{SHE_Ta,
  title={{Spin-torque switching with the giant spin Hall effect of tantalum}},
  author={Liu, Luqiao and Pai, Chi-Feng and Li, Yi and Tseng, HW and Ralph, DC and Buhrman, RA},
  journal={Science},
  volume={336},
  number={6081},
  pages={555--558},
  year={2012},
  publisher={American Association for the Advancement of Science}
}

@article{SHE_W_1,
  title={{Giant spin Hall effect and switching induced by spin-transfer torque in a W/Co$_{40}$Fe$_{40}$B$_{20}$/MgO structure with perpendicular magnetic anisotropy}},
  author={Hao, Qiang and Xiao, Gang},
  journal={Physical Review Applied},
  volume={3},
  number={3},
  pages={034009},
  year={2015},
  publisher={APS}
}

@article{SHE_W_2,
  title={{Enhanced spin-orbit torques by oxygen incorporation in tungsten films}},
  author={Demasius, Kai-Uwe and Phung, Timothy and Zhang, Weifeng and Hughes, Brian P and Yang, See-Hun and Kellock, Andrew and Han, Wei and Pushp, Aakash and Parkin, Stuart SP},
  journal={Nature Communications},
  volume={7},
  number={1},
  pages={10644},
  year={2016},
  publisher={Nature Publishing Group UK London}
}

@article{SHE_WTa_1,
  title={{Energy-efficient W$_{100-x}$Ta$_x$/CoFeB/MgO spin Hall nano-oscillators}},
  author={Behera, Nilamani and Fulara, Himanshu and Bainsla, Lakhan and Kumar, Akash and Zahedinejad, Mohammad and Houshang, Afshin and {\AA}kerman, Johan},
  journal={Physical Review Applied},
  volume={18},
  number={2},
  pages={024017},
  year={2022},
  publisher={APS}
}

@article{SHE_Pt_Au,
  title={{Temperature dependence of spin diffusion length and spin Hall angle in Au and Pt}},
  author={Isasa, Miren and Villamor, Estitxu and Hueso, Luis E and Gradhand, Martin and Casanova, F{\`e}lix},
  journal={Physical Review B},
  volume={91},
  number={2},
  pages={024402},
  year={2015},
  publisher={APS}
}

@article{MuMax3,
  title={{The design and verification of MuMax3}},
  author={Vansteenkiste, Arne and Leliaert, Jonathan and Dvornik, Mykola and Helsen, Mathias and Garcia-Sanchez, Felipe and Van Waeyenberge, Bartel},
  journal={AIP Advances},
  volume={4},
  number={10},
  year={2014},
  publisher={AIP Publishing}
}

@article{KMC,
  title={{Practical design rules for easy-axis engineering in field-free in-plane SOT-MRAM cells}},
  author={Wang, Haopeng and Ye, Zhuangzhuang and Zhu, Lin and Cai, Kaiming},
  journal={Applied Physics Letters},
  volume={128},
  number={19},
  year={2026},
  publisher={AIP Publishing}
}

@article{CFP,
  title={{Anatomy of type-X spin-orbit-torque switching}},
  author={Liu, Yan-Ting and Huang, Chao-Chung and Chen, Kuan-Hao and Huang, Yu-Hao and Tsai, Chia-Chin and Chang, Ting-Yu and Pai, Chi-Feng},
  journal={Physical Review Applied},
  volume={16},
  number={2},
  pages={024021},
  year={2021},
  publisher={APS}
}

@article{JZS,
  title={{Spin-current interaction with a monodomain magnetic body: A model study}},
  author={Sun, Jonathan Z},
  journal={Physical Review B},
  volume={62},
  number={1},
  pages={570},
  year={2000},
  publisher={APS}
}

@article{Taniguchi,
  title={{Critical current destabilizing perpendicular magnetization by the spin Hall effect}},
  author={Taniguchi, Tomohiro and Mitani, Seiji and Hayashi, Masamitsu},
  journal={Physical Review B},
  volume={92},
  number={2},
  pages={024428},
  year={2015},
  publisher={APS}
}

@article{AKent,
  title={{Dynamics of spin torque switching in all-perpendicular spin valve nanopillars}},
  author={Liu, H and Bedau, D and Sun, Jonathan Z and Mangin, St{\'e}phane and Fullerton, Eric E and Katine, JA and Kent, Andrew D},
  journal={Journal of Magnetism and Magnetic Materials},
  volume={358},
  pages={233--258},
  year={2014},
  publisher={Elsevier}
}

@article{TypeXY_TSMC,
  title={{2T1M and Complementary 3T2M Type-XY SOT-MRAM With High Performance and High Density}},
  author={Hu, C-Y and Song, MY and Chen, GL and Chen, KM and Chang, KT and Wang, IJ and Hsin, YC and Yang, SY and Li, SH and Wei, JH and others},
  journal={IEEE Electron Device Letters},
  volume={46},
  number={8},
  pages={1341--1344},
  year={2025},
  publisher={IEEE}
}

@inproceedings{TypeXY_Tohoku,
  title={{Low write power and Field-free sub-ns write speed SOT-MRAM cell with Design Technology of Canted SOT structure and Magnetic Anisotropy for NVM}},
  author={Nguyen, TVA and Naganuma, H and Honjo, H and Sato, Y and Tanigawa, T and Ikeda, S and Endoh, T},
  booktitle={2025 IEEE International Memory Workshop (IMW)},
  pages={1--4},
  year={2025},
  organization={IEEE}
}

@inproceedings{imec_R_macro,
  title={{High-density SOT-MRAM technology and design specifications for the embedded domain at 5nm node}},
  author={Gupta, Mohit and Perumkunnil, Manu and Garello, Kevin and Rao, Siddharth and Yasin, Farrukh and Kar, Gouri Sankar and Furn{\'e}mont, Arnaud},
  booktitle={2020 IEEE International Electron Devices Meeting (IEDM)},
  pages={24--5},
  year={2020},
  organization={IEEE}
}

@inproceedings{imec_extreme_scaling,
  title={{Scaling the SOT track -- A path towards maximizing efficiency in SOT-MRAM}},
  author={Van Beek, Simon and Cai, Kaiming and Yasin, Farrukh and Hody, Hubert and Talmelli, Giacomo and Nguyen, Van Dai and Vergel, N Franchina and Palomino, A and Trovato, Anna and Wostyn, Kurt and others},
  booktitle={2023 International Electron Devices Meeting (IEDM)},
  pages={1--4},
  year={2023},
  organization={IEEE}
}

@article{FLT_1,
  title={{Coherent subnanosecond switching of perpendicular magnetization by the fieldlike spin-orbit torque without an external magnetic field}},
  author={Legrand, William and Ramaswamy, Rajagopalan and Mishra, Rahul and Yang, Hyunsoo},
  journal={Physical Review Applied},
  volume={3},
  number={6},
  pages={064012},
  year={2015},
  publisher={APS}
}

@article{FLT_2,
  title={{Tailoring the switching efficiency of magnetic tunnel junctions by the fieldlike spin-orbit torque}},
  author={Krizakova, Viola and Hoffmann, Marco and Kateel, Vaishnavi and Rao, Siddharth and Couet, Sebastien and Kar, Gouri Sankar and Garello, Kevin and Gambardella, Pietro},
  journal={Physical Review Applied},
  volume={18},
  number={4},
  pages={044070},
  year={2022},
  publisher={American Physical Society}
}

@article{FLT_3,
  title={{Oscillatory spin-orbit torque switching induced by field-like torques}},
  author={Lee, Jong Min and Kwon, Jae Hyun and Ramaswamy, Rajagopalan and Yoon, Jungbum and Son, Jaesung and Qiu, Xuepeng and Mishra, Rahul and Srivastava, Shalabh and Cai, Kaiming and Yang, Hyunsoo},
  journal={Communications Physics},
  volume={1},
  number={1},
  pages={2},
  year={2018},
  publisher={Nature Publishing Group UK London}
}

@article{arXiv_2T,
  title={{Cooperative STT and SOT switching in perpendicular magnetic tunnel junctions: Role of the pulse-end magnetization state}},
  author={Zhu, Zeyi and Ma, Ding and Zhang, Kai and Wu, Mingwei and Huang, Yi and Niu, Jiarui and Zhang, Shuai and Yin, Mengdi and Mak, Ka-San and Chen, Lina and others},
  journal={arXiv preprint arXiv:2610.11191},
  year={2026}
}

\end{document}